\documentclass[sigconf, screen]{acmart}

\usepackage{colortbl}
\usepackage[utf8]{inputenc}

\AtBeginDocument{%
  }

\copyrightyear{2027}
\acmYear{2027}
\setcopyright{cc}
\setcctype{by-nc-nd}
\acmConference[CHI '27]{Proceedings of the 2027 CHI Conference on Human Factors in Computing Systems}{May 10--14, 2027}{Pittsburgh, PA, USA}
\acmBooktitle{Proceedings of the 2027 CHI Conference on Human Factors in Computing Systems (CHI '27), May 10--14, 2027, Pittsburgh, PA, USA}
\acmDOI{10.1145/3856830.3875717}
\acmISBN{979-8-4007-3071-9/2027/05}

\begin{document}

%%
%% The "title" command has an optional parameter,
%% allowing the author to define a "short title" to be used in page headers.
\title{Configuring AI Learning Peers: How AI Competence and Agency Shape Learning, Relationships, and Collaboration}

%%
%% The "author" command and its associated commands are used to define
%% the authors and their affiliations.
%% Of note is the shared affiliation of the first two authors, and the
%% "authornote" and "authornotemark" commands
%% used to denote shared contribution to the research.
\author{Zhengtao Xu}
\email{xuzhengtao@u.nus.edu}
\orcid{0009-0003-4429-4768}
\affiliation{%
  \department{Computer Science}
  \institution{National University of Singapore}
  \city{Singapore}
  \country{Singapore}
}

\author{Jiayi Zhang}
\email{zhang.jiayi@u.nus.edu}
\orcid{0009-0007-7442-5430}
\affiliation{%
  \department{Computer Science}
  \institution{National University of Singapore}
  \city{Singapore}
  \country{Singapore}
}

\author{Junti Zhang}
\email{juntizhang@u.nus.edu}
\orcid{0009-0005-4107-1563}
\affiliation{%
  \department{Institute of Data Science}
  \institution{National University of Singapore}
  \city{Singapore}
  \country{Singapore}
}

\author{Yi-Chieh Lee}
\email{yclee@nus.edu.sg}
\orcid{0000-0002-5484-6066}
\affiliation{%
  \department{Computer Science}
  \institution{National University of Singapore}
  \city{Singapore}
  \country{Singapore}
}

%%
%% By default, the full list of authors will be used in the page
%% headers. Often, this list is too long, and will overlap
%% other information printed in the page headers. This command allows
%% the author to define a more concise list
%% of authors' names for this purpose.
% \renewcommand{\shortauthors}{Trovato et al.}

%%
%% The abstract is a short summary of the work to be presented in the
%% article.
\begin{abstract}
  AI agents can participate in collaborative learning as peers, solving problems alongside learners. Such AI peers can differ in the accuracy of their task knowledge (competence) and in how much control they take over shared work (agency). Yet how these dimensions independently and jointly affect learning, learner--AI relationships, and collaboration remains unclear. We conducted a 2 $\times$ 2 between-subjects study ($N = 128$), varying an LLM-based peer’s competence and agency. We found that high competence improved team and individual post-test performance, but learners perceived the AI as a less equal partner. With low-competence peers, learners challenged AI contributions more frequently, yet often developed erroneous AI reasoning without contesting it. Competence and agency also interacted: under high competence, high agency reduced learner control and increased mental demand and effort. These findings inform AI peer designs that distinguish learning and relational goals, support error repair, and set AI agency relative to its competence.
\end{abstract}

%%
%% The code below is generated by the tool at http://dl.acm.org/ccs.cfm.
%% Please copy and paste the code instead of the example below.
%%


%%
%% Keywords. The author(s) should pick words that accurately describe
%% the work being presented. Separate the keywords with commas.
%% A "teaser" image appears between the author and affiliation
%% information and the body of the document, and typically spans the
%% page.

\begin{teaserfigure}
  \centering
  \includegraphics[width=0.95\textwidth]{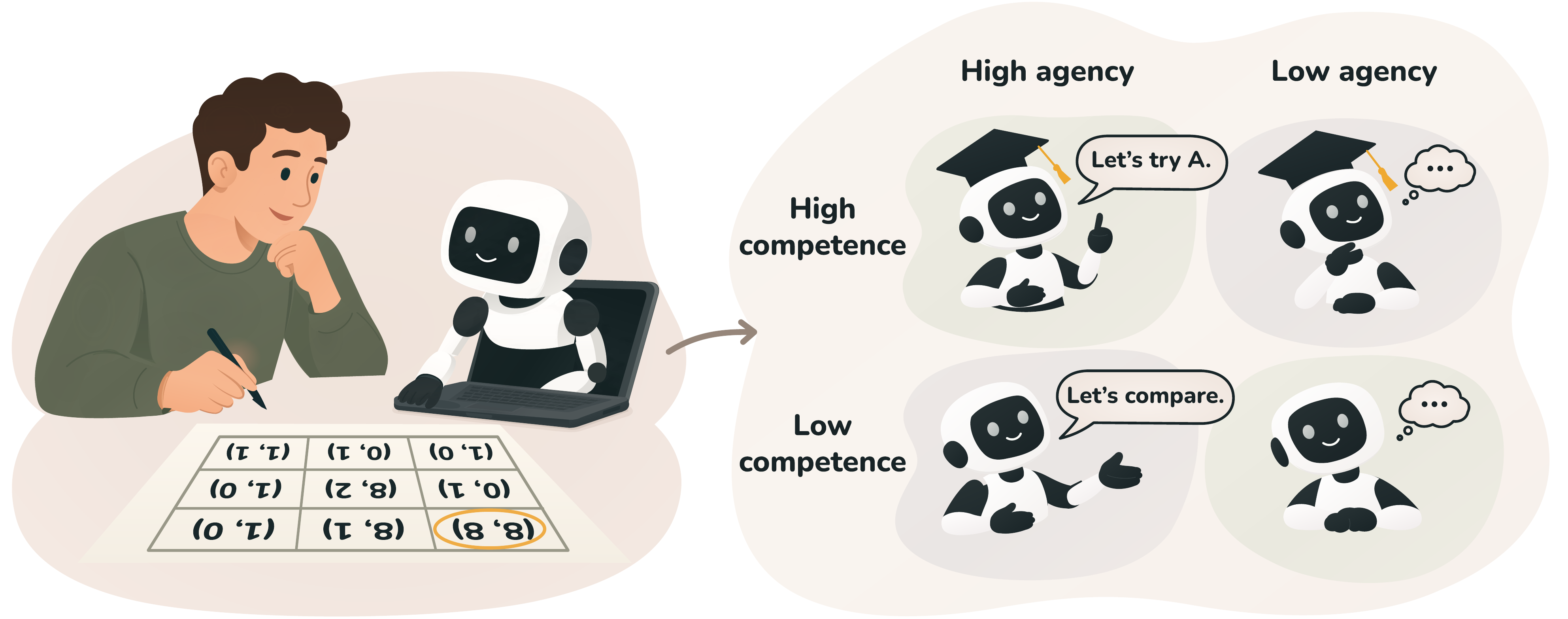}
  \caption{Our study explores how AI peer competence and agency shape human--AI collaborative learning. Left: a learner and an AI peer discuss a game-theory problem. Right: the $2 \times 2$ design crosses AI competence (rows: high, low) with AI agency (columns: high, low).}
  \label{fig:teaser}
  \Description{On the left, a learner and an AI peer represented by a robot emerging from a laptop consider a three-by-three payoff matrix, with one cell circled. An arrow leads to four AI peer configurations arranged in a two-by-two grid. Rows represent high competence above low competence; columns represent high agency on the left and low agency on the right. The high-competence peers wear graduation caps. The high-agency peers gesture and say ``Let's try A.'' and ``Let's compare.'' Both low-agency peers have thought bubbles containing a horizontal ellipsis. High agency denotes proactively proposing and coordinating next steps; low agency denotes following the learner's lead. The robots are conceptual representations of conversational AI peers, not physical robots used in the study.}
\end{teaserfigure}

%%
%% This command processes the author and affiliation and title
%% information and builds the first part of the formatted document.
\maketitle

\section{Introduction}

Collaborative learning brings learners together to develop understanding through shared activity \cite{dillenbourg1999you}. By explaining ideas, comparing perspectives, and coordinating their work, learners can build understanding together \cite{webb1989peer, roschelle1995construction, jarvela2013new}. Prior studies further suggest that collaborative learning can improve achievement and related learning outcomes under appropriate conditions \cite{springer1999effects, kyndt2013meta}. Building on this tradition, computer-supported collaborative learning (CSCL) has examined how technologies support these processes by structuring interaction and providing shared spaces for joint work \cite{stahl2006cscl, jeong2016seven}. In these studies, technology mainly supported communication and coordination, while learners themselves explained ideas, questioned one another, and developed a shared understanding.

LLM-based agents expand this role by contributing directly to ongoing learning conversations. They can respond to learners’ explanations, question their reasoning, and introduce alternative ideas as the discussion develops \cite{yan2025passive, kumar2026human, lyu2026designing}. When designed and introduced as partners in a shared learning activity, these agents could serve as AI peers \cite{kim2006social, xu2026you}. The peer framing emphasizes learning together, rather than primarily instructing learners as a tutor or being taught by them as a teachable agent \cite{johnson2016face, chase2009teachable}. It draws on peer-learning principles of relative equality and shared responsibility, with both partners contributing ideas and questioning each other’s reasoning \cite{damon1989critical, boud1999peer, topping2005trends}. Whether learners experience an AI peer as an equal partner, however, is an empirical question, which we examine through \emph{perceived peerness}. For AI peers, these principles also raise a design question: how should an agent contribute knowledge and guide shared work while presented as a peer?

Recent studies have explored AI peers from various perspectives. Some AI peers act as knowledgeable collaborators and critics \cite{sixu2024developing, oppenheimer2025you}, as well as fallible or novice-like partners \cite{weijers2025intuition, moribe2025imitating, kumar2026human}. AI peers also vary in initiative, from low-initiative or externally orchestrated participation \cite{lyu2026designing, tokida2026design} to proactive facilitation of discussion and disagreement \cite{liu2024peergpt, tanprasert2026exploring}. Despite sharing the peer role, these systems differ in the knowledge they contribute and their influence over collaboration. Earlier learning-companion research crossed companion competence with proactive versus responsive interaction, but used prescripted comments and examined learning and attitudes toward the agent \cite{kim2006pedagogical}. Such designs cannot show whether a more competent peer is still experienced as an equal, whether its initiative costs learners control, or how learners handle its errors in unfolding dialogue. Existing LLM-based studies, in turn, rarely separate these dimensions within a consistent peer role.

\citeauthor{dillenbourg1999you}'s account of symmetry in collaborative learning distinguishes what partners know (knowledge), how they participate in shared work (action), and their social positions (status) \cite{dillenbourg1999you}. Building on this distinction, we keep the AI's assigned peer role constant and focus on knowledge accuracy (competence) and control over shared work (agency). \emph{Competence} describes the accuracy and consistency of the peer's task knowledge and reasoning. Reliable reasoning can support understanding but may also encourage learners to defer to the peer \cite{kim2006pedagogical, dillenbourg1999you}. Fallible contributions may prompt error diagnosis and correction, although their value depends on learners' knowledge and available support \cite{grosse2007finding, mclaren2015delayed}. \emph{Agency} describes how much control the peer takes over shared work \cite{borchers2026decides}: how far it initiates, directs, and regulates joint problem solving. Greater initiative may guide shared reasoning but also shift decisions about goals and next steps away from learners \cite{jarvela2013new, tanprasert2026exploring}. Lower initiative may leave learners more responsible for recognizing when they need support \cite{koedinger2007exploring}. Because learners may respond differently to initiative from a reliable versus fallible peer, the effects of competence and agency warrant joint examination.

We therefore conducted a 2 $\times$ 2 between-subjects study ($N = 128$) to examine how AI-peer competence and agency independently and jointly shape learning, relationships, and collaboration. Participants learned about Nash equilibrium and completed three collaborative problems with an AI peer. We collected pre- and post-test scores, questionnaire responses, and interaction logs. 
The results show that higher AI competence improved team performance and individual post-test performance, but learners perceived the AI as a less equal partner. Under low competence, learners challenged AI contributions more frequently, yet often developed erroneous AI reasoning without contesting it. Competence and agency also interacted: under high competence, high versus low agency reduced learner control and increased mental demand and effort. Together, these findings inform how future AI peers can be designed with respect to their competence and agency.

\begingroup
\setlength{\listisep}{0pt}
\setlength{\partopsep}{0pt}
This work makes three contributions to research on AI learning peers:
\begin{itemize}
    \setlength{\itemsep}{0.25em}
    \setlength{\parsep}{0pt}
    \item We provide empirical evidence from generative learner--AI collaboration that separates an AI peer's learning value from its perceived equality, shows that the consequences of its agency depend on its competence, and traces how learners challenge, repair, or carry forward its errors in dialogue.
    \item We contribute a theoretical perspective that extends knowledge and action symmetry in collaborative learning to AI peers, holding the AI's assigned peer status constant while treating competence and agency as separate but interacting dimensions.
    \item We outline design implications for AI learning peers that distinguish learning and relational goals, support error identification and repair, and set AI agency relative to its competence.
\end{itemize}
\endgroup

\section{Related Work}

\subsection{AI Peers in Collaborative Learning}

Collaborative learning provides opportunities for learners to explain ideas, negotiate interpretations, and develop a shared understanding of a problem \cite{roschelle1995construction}. It can also generate socio-cognitive conflict, prompting learners to reconsider their perspectives \cite{doise1984social}. Besides, effective collaboration involves setting shared goals, monitoring progress, and coordinating learning activities \cite{jarvela2013new}. AI systems can support these processes by mediating and orchestrating interaction among human learners \cite{ba2026artificial, adamson2014towards}. Many studies also implement AI systems participating directly in collaborative learning, positioned as fellow participants who contribute to a shared learning activity \cite{liu2024peergpt, tanprasert2026exploring}. Their intended role emphasizes working alongside learners, rather than primarily providing instruction as tutors \cite{johnson2016face} or being taught by learners as teachable agents \cite{chase2009teachable}. This distinction concerns the relationship being established, rather than whether the agent offers explanations or requests help during an interaction.

The idea of an artificial learning partner predates the emergence of contemporary LLMs, dating back to early learning companion systems \cite{chan1990learning}. Integration-Kid supported joint problem solving through negotiation and shared responsibility for decisions and actions \cite{chan1991integration}. An embodied conversational agent, Sam, extended virtual peer interaction to storytelling, taking turns with children and modeling more advanced narrative practices \cite{ryokai2003virtual}. A human-computer collaborative learning system called People Power paired a human learner with a computational co-learner to explore how electoral rules influence seat allocation through election simulations \cite{dillenbourg1992people}. Although these systems relied on specialized representations and constrained interaction mechanisms, they already treated participation and coordination as important aspects of learning-companion design.

LLM-based agents extend this tradition by generating contributions that respond to the evolving content of a conversation. Recent studies explore AI peers in design-related learning \cite{liu2024peergpt,liu2024classmeta}, mathematics \cite{yue2024mathvc}, physics \cite{weijers2025intuition}, and language learning \cite{moribe2025imitating}. Their contributions range from proposing ideas and asking questions to helping coordinate shared activities. Other designs emphasize constructive disagreement, engaging learners in examining and strengthening arguments through sustained discussion \cite{tanprasert2026exploring}. Similarly, research on argumentative writing positions LLMs as collaborative partners whose critiques learners incorporate or rebut when revising their essays \cite{oppenheimer2025you}. Together, these examples illustrate different ways of participating as a learning partner, rather than a single model of AI peer interaction.

However, an intended peer identity does not guarantee that learners experience the agent as an equal partner. Participatory research with students highlights expectations for both useful assistance and continued learner control over collaboration \cite{lyu2026designing}. These expectations suggest that the peer label alone leaves important aspects of the relationship unspecified. \citeauthor{dillenbourg1999you}'s distinction between symmetry of status, knowledge, and action offers a useful lens for examining this variation \cite{dillenbourg1999you}. An agent's intended social position does not determine either the knowledge it contributes or its influence over the shared activity. Building on this perspective, our work examines competence and agency as two dimensions of AI peer design. The following subsection reviews how prior research configures these dimensions and investigates their implications for collaborative learning.

\subsection{Configuring AI Peers: Competence and Agency}

Collaborative-learning research distinguishes partners' knowledge, status, and scope for action \cite{dillenbourg1999you}, while learning-companion research identifies competence and interaction control as important design considerations \cite{kim2006social}. Building on these perspectives, we use competence to describe the accuracy and consistency of an AI peer's task knowledge and reasoning \cite{kim2006pedagogical}. We use agency to describe how much control the AI peer takes over the shared activity: how far it initiates, directs, and regulates joint work \cite{borchers2026decides}. This definition draws on research on interaction control and collaborative regulation \cite{kim2006social, jarvela2013new}, as well as HCI work on mixed-initiative interaction, which examines how initiative in setting goals and taking next steps is shared between people and systems \cite{horvitz1999principles, allen1999mixed}. Because control over shared work is distributed between partners, the AI's agency also bears on how much control remains with learners, which we examine as an outcome. Using these definitions, we organize representative configurations from previous AI learning-peer research within a two-dimensional framework, selected to illustrate how these dimensions vary across existing systems, summarized in Table~\ref{tab:peer-configurations}. This mapping makes different combinations of knowledge contribution and control over shared work visible across systems, rather than treating the peer role as a uniform configuration.

\begin{table*}[t]
    \centering
    \caption{Representative AI learning peers mapped by competence and agency.}
    \label{tab:peer-configurations}
    \Description{A two-by-two table that maps AI learning peers from prior work by competence (rows) and agency (columns). High competence and high agency: Mike (proactive), Robin / L2TOR, an LLM-empowered discussion peer, OnlineMate's Critical Challenger, and Duolingo Video Call with Lily. High competence and low agency: Mike (responsive), EduAgents, PeerGPT's engineer, OnlineMate's Fundamentals Checker, and Praktika Free Talk. Low competence and high agency: Mike (proactive), Troublemaker, and Alice and Charlie. Low competence and low agency: Mike (responsive), EduAgents, LCAA, and CSAL / Jordan.}
    \footnotesize
    \setlength{\tabcolsep}{7pt}
    \renewcommand{\arraystretch}{1.12}
    \setlength{\extrarowheight}{3pt}
    \setlength{\aboverulesep}{0pt}
    \setlength{\belowrulesep}{0pt}

    \begin{tabular}{
        >{\raggedright\arraybackslash}p{0.15\textwidth}
        >{\raggedright\arraybackslash}p{0.38\textwidth}
        >{\raggedright\arraybackslash}p{0.38\textwidth}}
        \toprule
        \rowcolor{black!5}
        & \textbf{High agency}
        & \textbf{Low agency} \\
        \midrule

        \cellcolor{black!5}\textbf{High competence}
        & \textbf{Mike} (knowledgeable, proactive)
          \cite{kim2006pedagogical}
          \par\smallskip
          \textbf{Robin / L2TOR} (knowledgeable, directive)
          \cite{van2021individual}
          \par\smallskip
          \textbf{LLM-empowered discussion peer}
          (knowledgeable, proactive)
          \cite{sixu2024developing}
          \par\smallskip
          \textbf{OnlineMate}: Critical Challenger
          (knowledgeable, proactive)
          \cite{gao2025onlinemate}
          \par\smallskip
          \textbf{Duolingo Video Call with Lily}: guided flow
          (knowledgeable, proactive)
          \cite{henry2025lily}

        & \textbf{Mike} (knowledgeable, responsive)
          \cite{kim2006pedagogical}
          \par\smallskip
          \textbf{EduAgents} (knowledgeable, responsive)
          \cite{hietala1998competence}
          \par\smallskip
          \textbf{PeerGPT}: engineer (knowledgeable, learner-led)
          \cite{liu2024peergpt}
          \par\smallskip
          \textbf{OnlineMate}: Fundamentals Checker
          (knowledgeable, responsive)
          \cite{gao2025onlinemate}
          \par\smallskip
          \textbf{Praktika} Free Talk (knowledgeable, learner-led)
          \cite{praktika}
        \\
        \midrule[0.3pt]

        \cellcolor{black!5}\textbf{Low competence}
        & \textbf{Mike} (fallible, proactive)
          \cite{kim2006pedagogical}
          \par\smallskip
          \textbf{Troublemaker} (deliberately fallible, proactive)
          \cite{aimeur1997some}
          \par\smallskip
          \textbf{Alice and Charlie}: peers-only
          (fallible, proactive)
          \cite{kumar2026human}

        & \textbf{Mike} (fallible, responsive)
          \cite{kim2006pedagogical}
          \par\smallskip
          \textbf{EduAgents} (fallible, responsive)
          \cite{hietala1998competence}
          \par\smallskip
          \textbf{LCAA} (fallible, task-following)
          \cite{moribe2025imitating}
          \par\smallskip
          \textbf{CSAL / Jordan} (fallible, responsive)
          \cite{lippert2020multiple}
        \\
        \bottomrule
    \end{tabular}

    \vspace{4pt}
    \begin{minipage}{\textwidth}
        \footnotesize
        \textit{Note.} Classifications and descriptors reflect our interpretation of the specified roles and modes from published design descriptions. Competence refers to displayed knowledge and accuracy, whereas agency refers to control over the shared activity.
    \end{minipage}
\end{table*}

These configurations raise a tension between reliable support and opportunities for learners to reason for themselves. Reliance on another's expertise can support goal attainment while potentially limiting the development of one's own capabilities \cite{bandura2001social}. Conversely, fallible contributions may create opportunities for error diagnosis and correction. Research on erroneous examples demonstrates learning benefits when students identify, explain, and repair mistakes \cite{mclaren2015delayed}. However, \citeauthor{grosse2007finding} found that learners with weaker prior knowledge benefited more from correct examples alone \cite{grosse2007finding}. These findings suggest that the value of fallible contributions depends on how learners process them and what support is available.

Agency affects who initiates contributions and regulates the course of collaboration \cite{jarvela2013new}. Greater AI initiative may organize productive exchanges, but its value depends on whether learners continue to contribute their own reasoning \cite{chi2014icap}. Conversely, leaving initiation to learners requires them to recognize difficulties and request appropriate support. Research on intelligent tutoring systems shows that these help-seeking skills can themselves require metacognitive scaffolding \cite{roll2011improving}. This tension echoes the assistance dilemma \cite{koedinger2007exploring}: when should a learning environment provide guidance, and when should it leave learners to work through difficulties?

However, whether these trade-offs carry over to generative AI peers remains an empirical question. \citeauthor{kim2006pedagogical} already crossed companion competency with proactive versus responsive interaction \cite{kim2006pedagogical}, but their agents delivered prewritten comments at predetermined stages or upon request, without generating responses to learners' unfolding reasoning. This limits what such designs can reveal: prescripted errors cannot enter and persist in learners' reasoning, and prescripted initiative cannot redirect learners' own proposals. Their study also examined learning and attitudes toward the companion, but not whether learners experienced it as an equal partner or how its initiative affected their control and workload. We address these questions by crossing competence and agency in an LLM-based AI peer whose errors and initiative unfold through content-responsive dialogue, and by examining perceived equality, learner control, and workload alongside learning outcomes and the collaboration process.

\subsection{Research Questions}

Our research questions address learning and task performance, the learner--AI relationship, collaborative experience, and the interaction process. Specifically, we ask:

\begin{itemize}
    \setlength{\itemsep}{0.25em}
    \setlength{\topsep}{0.25em}
    \item \textbf{RQ1:} How do an AI peer's competence and agency influence collaborative task performance and learners' knowledge gain?
    \item \textbf{RQ2:} How do these two dimensions shape learners' perceptions of their relationship with the AI peer and their collaborative experience?
    \item \textbf{RQ3:} How do these two dimensions shape the collaboration process between the learner and the AI peer?
\end{itemize}

\section{Methods}

\subsection{Peer Agent Design}
We use a 2 $\times$ 2 between-subjects design that varies the AI peer's competence (high vs. low) and agency (high vs. low). We present the AI peer as Alex, a learning partner shown in the chat interface with the same name, a young male-presenting avatar, and the label ``your AI peer'' in every condition. We chose a common first name and a young appearance to present the AI as a peer rather than an instructor. These cues give the AI peer a stable identity across conditions \cite{araujo2018living, kim2007pedagogical}.

\subsubsection{Competence and agency manipulations}
\label{sec:agent-manipulations}
\leavevmode\par

\noindent\textbf{Competence:} Drawing on research on knowledge symmetry and peer-agent competence in collaborative learning \cite{dillenbourg1999you, kim2006pedagogical}, we define this factor as the accuracy and consistency of the AI peer's task understanding and reasoning. In the high-competence conditions, the AI peer is configured to provide accurate, conceptually sound, and task-grounded reasoning \cite{sixu2024developing}. In the low-competence conditions, the AI peer is configured as a fallible novice whose contributions may express a predefined task-specific misconception, incomplete reasoning, or calibrated uncertainty \cite{weijers2025intuition, kumar2026human, moribe2025imitating}. These errors are intended to represent a novice partner's limited knowledge.

\noindent\textbf{Agency:} Agency concerns how much control the AI peer takes over shared work: how far it initiates, directs, and regulates joint problem solving \cite{dillenbourg1999you, borchers2026decides}. The high-agency AI peer is configured to contribute a bounded local judgment and, when appropriate, propose a concrete next target, challenge inconsistencies, or coordinate and summarize shared progress \cite{liu2024peergpt, tanprasert2026exploring, gao2025onlinemate}. The low-agency AI peer responds substantively to the learner-selected target but does not independently choose the next target or organize the problem-solving sequence \cite{lyu2026designing}.

\noindent\textbf{Crossing competence and agency:} We implement the two dimensions as separate profiles (Section~\ref{sec:implementation}), each specified to leave the other unchanged. Competence determines what the AI peer knows and how reliably it reasons, so the low-competence peer stays equally engaged and shows its limited knowledge only through its reasoning. Agency determines who selects the next target and organizes the work, so the low-agency peer still reasons fully about the learner's chosen target. Each level combines behaviors that commonly co-occur in prior peer designs (Table~\ref{tab:peer-configurations}), such as misconceptions, incomplete reasoning, and uncertainty for low competence, or proposing targets, challenging, and summarizing for high agency.

\subsubsection{Agent implementation and experimental control}
\label{sec:implementation}

\begin{figure*}[t]
    \centering
    \includegraphics[width=\textwidth]{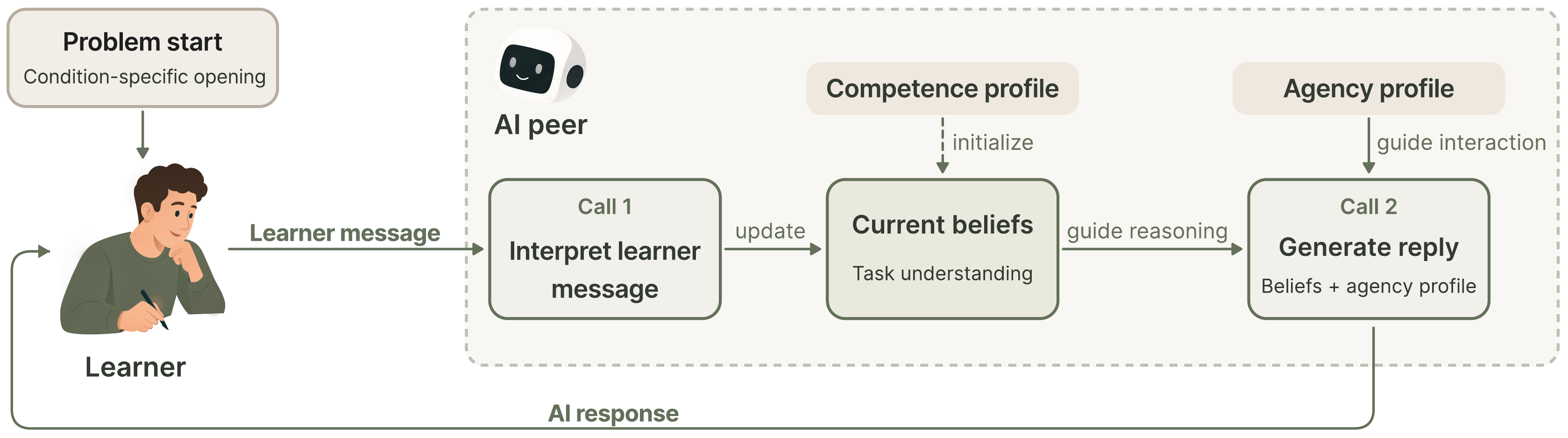}
    \caption{Peer-agent control pipeline. Each problem begins with a condition-specific opening. After each learner message, Call~1 interprets the contribution and updates the AI peer's current beliefs, the problem-specific dialogue state that includes the status of each misconception. Call~2 generates the reply from these beliefs, the problem materials and conversation, and the assigned profiles. The competence profile sets the initial beliefs at the start of each problem (dashed arrow) and also shapes how the low-competence peer expresses incomplete reasoning or uncertainty in Call~2; the figure shows only its initializing role for simplicity. Both calls use the same underlying model.}
    \Description{A flow diagram of the interaction loop between a learner and the AI peer. A condition-specific opening starts the problem and leads to the learner, who sends a message to the AI peer. Inside the AI peer, Call 1 interprets the learner message and updates the AI peer's current beliefs, which represent its task understanding. A dashed arrow shows that the competence profile initializes these beliefs. The current beliefs guide the reasoning in Call 2, which generates the reply, while the agency profile guides the interaction. The AI response returns to the learner, and the loop repeats.}
    \label{fig:peer-agent-design}
\end{figure*}

All four conditions use the same \texttt{gpt-5.6-terra} model with high reasoning effort. Competence is implemented through a condition-specific competence profile and a problem-specific dialogue state (the AI peer's current beliefs in Figure~\ref{fig:peer-agent-design}) that persists across turns. The high-competence profile permits accurate, task-relevant reasoning from the outset. In the low-competence conditions, the state begins with two or three predefined, task-specific misconceptions per problem (Table~\ref{tab:agent-misconceptions}). Agency is implemented through condition-specific agency prompts and response contracts that determine whether the AI peer may propose the next local target and coordinate the joint work or follow the learner's direction.

Each collaborative problem begins with a prewritten, condition-specific opening. After each learner message, one structured-output call interprets the contribution and updates the dialogue state. Each misconception starts as \textit{pending} and does not shape the AI peer's replies. When a pending misconception becomes relevant to the current discussion, the call marks it \textit{introduced}, and the AI peer then reasons from it, with at most one misconception introduced at a time. The call marks a misconception \textit{corrected} only when the learner explains why it is wrong or gives a concrete counterexample; disagreement alone does not count. A corrected misconception no longer guides replies, and another can be introduced only after one ordinary exchange. On turns without an introduced misconception, the low-competence AI peer may still show incomplete reasoning or uncertainty, as specified by its profile. A second call generates the AI peer's response from the problem materials, the full current-problem conversation, the updated state, and the assigned competence and agency profiles. The shared response contract limits each reply to one reasoning target and sets a limit of 60 words. Figure~\ref{fig:peer-agent-design} summarizes this state-update and response-generation pipeline. Core peer-agent prompts are provided in Appendix~\ref{app:agent-prompts}.

\subsection{Task and Procedure}

In our study, participants engage in a collaborative problem-solving task in which they work with the AI peer to identify all pure-strategy Nash equilibria in each of three games. We use Nash equilibrium as the target learning concept because it can be introduced in a brief tutorial and its solutions can be verified through concrete best-response and unilateral-deviation checks \cite{osborne2004introduction}. Identifying all equilibria involves comparing payoffs to find each player's best responses, checking whether any player could gain by deviating unilaterally, and searching the strategy profiles exhaustively. Collaboratively, the pair must decide which profiles to examine, verify each comparison, and agree on when their answer is complete. These demands make both manipulated dimensions consequential for joint problem-space construction \cite{roschelle1995construction}: competence affects whether individual comparisons are correct, whereas agency affects who decides what to check next and when to move on.

\begin{figure*}[t]
    \centering
    \includegraphics[width=\textwidth]{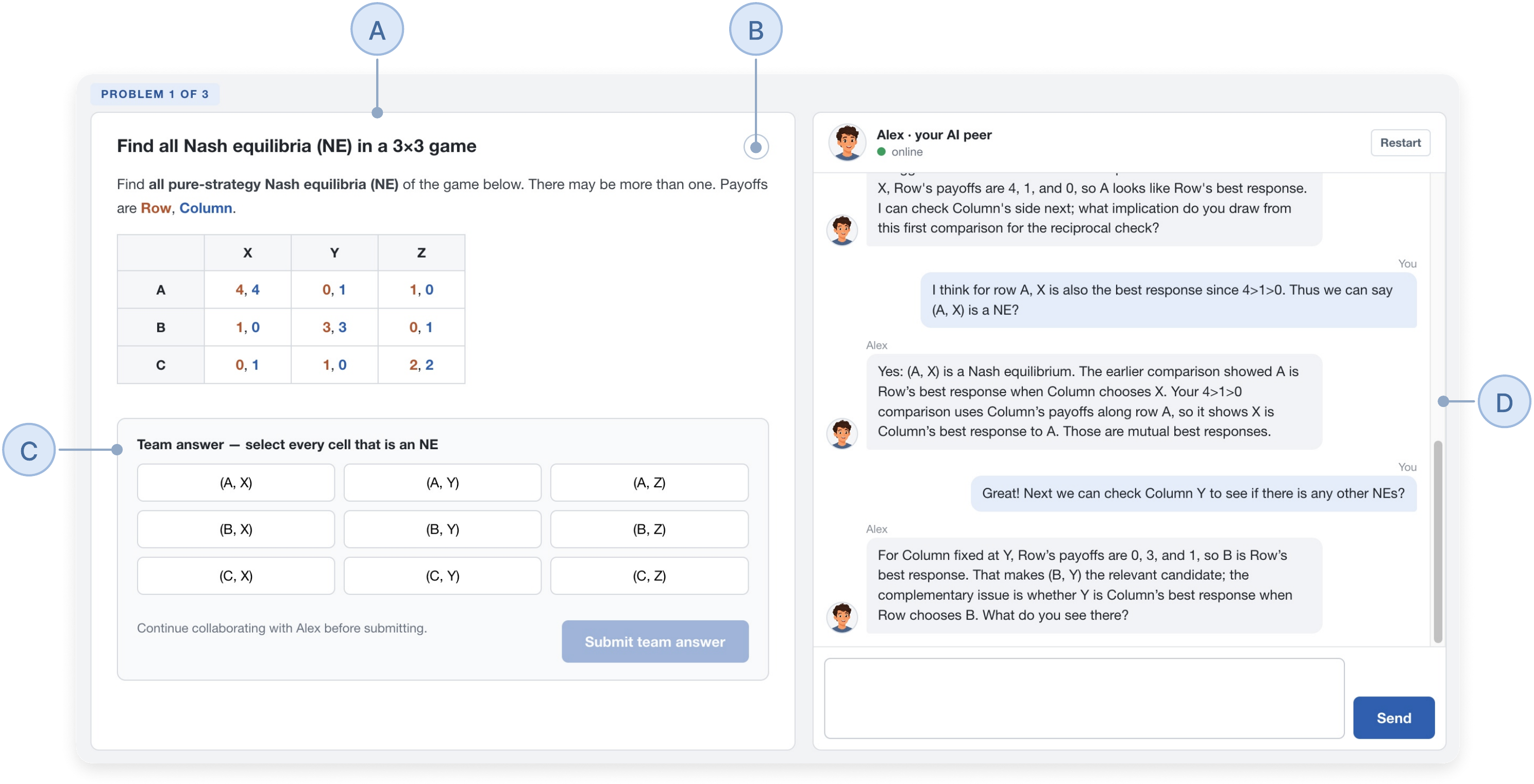}
    \caption{Experimental interface for collaborative learning with the AI peer. (A) Problem context, including task progress, instructions, and the payoff matrix. (B) On-demand Nash-equilibrium reminder. (C) Shared team-answer area for selecting candidate profiles and submitting an answer. (D) Chat interface showing Alex's identity and status, the ongoing conversation, and the message input window.}
    \Description{A screenshot of the Problem 1 collaborative learning interface. The left panel contains the task progress, problem instructions, payoff matrix, a concept-reminder control, and the shared team-answer area. The right panel contains Alex's identity and status, the conversation history, and the message composer. Light-blue callouts label the problem context, concept reminder, team-answer area, and chat interface.}
    \label{fig:experimental-interface}
\end{figure*}

The three problems increase in structural complexity, from a two-player 3 $\times$ 3 game to a two-player 4 $\times$ 4 game and then a three-player game (Appendix~\ref{app:collaborative-problems}). All participants complete the problems in this order, so task complexity is held constant across conditions. For each problem, the pair is instructed to discuss and check their reasoning in a persistent chat before submitting a team answer. Correctness feedback is withheld until the final debrief so that participants receive no outcome information before completing all three problems. The collaborative learning interface is shown in Figure~\ref{fig:experimental-interface}.

\begin{figure*}[t]
    \centering
    \includegraphics[width=\textwidth]{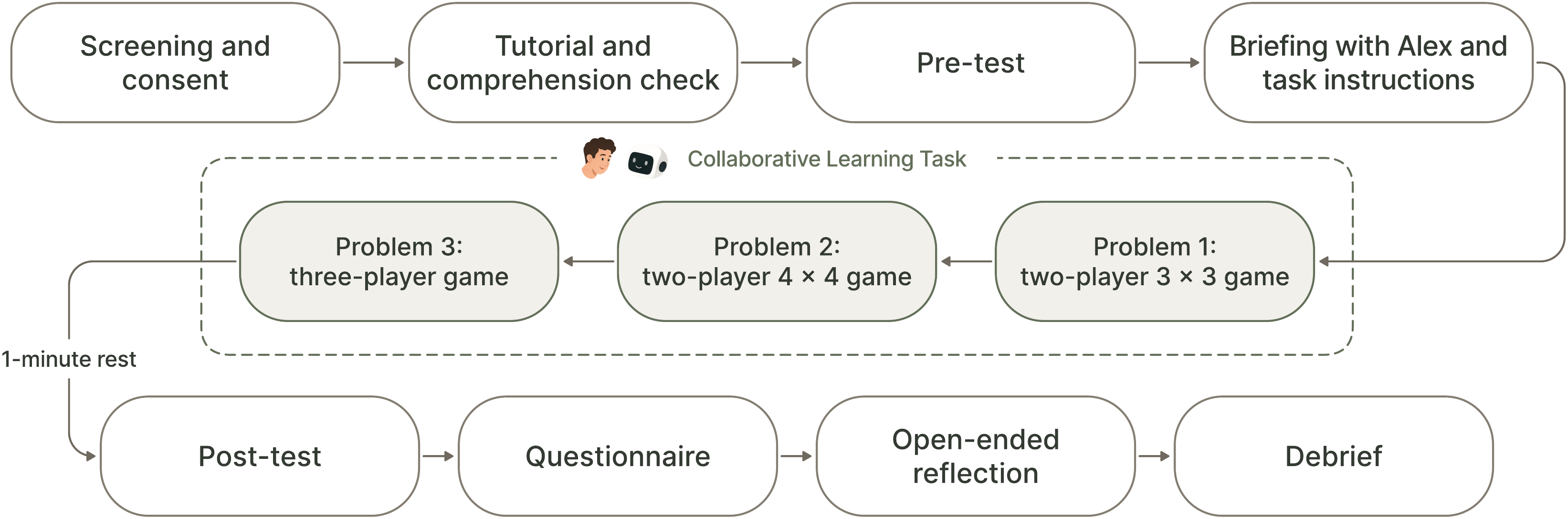}
    \caption{Study procedure. Participants complete screening and consent, a tutorial and comprehension check, and a pre-test before working with the AI peer on three collaborative problems. Following a one-minute rest, they complete the post-test, questionnaire, open-ended reflection, and debrief.}
    \Description{A three-row flowchart of the study. The top row proceeds from screening and consent to a tutorial and comprehension check, a pre-test, and a briefing with Alex. The middle row proceeds in reverse direction through three collaborative learning problems. After a one-minute rest, the bottom row proceeds through the post-test, questionnaire, open-ended reflection, and debrief.}
    \label{fig:study-procedure}
\end{figure*}

The whole study is designed to last approximately 60 minutes. After a prior-knowledge screen, eligible participants provide informed consent and work through a brief tutorial on payoff matrices and the definition of Nash equilibrium. Participants then independently complete a pre-collaboration test. They next receive a brief, standardized greeting from Alex and review the collaboration instructions. They then work with the AI peer on three collaborative problems and submit one team answer for each problem. After a one-minute rest, participants independently complete a near-transfer post-test. They subsequently complete a survey and respond to open-ended questions. Finally, the debrief discloses the competence and agency manipulations and provides the correct answers to the three collaborative problems. The overall study procedure is summarized in Figure~\ref{fig:study-procedure}.

\subsection{Participants}

We recruited adults residing in North America through Cloud\-Research Connect\footnote{\url{https://connect.cloudresearch.com/}}. Eligible participants were fluent in English, aged 18 years or older, and held at least a high school diploma or equivalent credential. We further restricted eligibility to individuals who had neither previously learned about Nash equilibrium nor taken coursework covering game theory. The study protocol was approved by the university's research ethics committee.

An a priori power analysis for a 2 $\times$ 2 between-subjects ANOVA indicated that a sample of 128 was required to detect a medium-sized interaction effect ($f = .25$, $\alpha = .05$, power $= .80$). We therefore aimed for a final sample of 128 participants, with 32 in each condition. The recruitment platform randomly assigned participants to one of the four conditions before they began the study. Of those who began, 8 were screened out for not meeting the eligibility criteria, 6 for failing the comprehension check after the tutorial, and 1 for failing an attention check. The remaining 128 participants completed all study components, with no missing data, and were included in all analyses.

The final sample ranged in age from 18 to 60 years ($M = 37.26$, $SD = 10.04$). Of these participants, 57 identified as men, 70 as women, and 1 as non-binary. Regarding racial background, 86 identified as White, 15 as Black or African American, 15 as Asian (8 Chinese, 3 Korean, and 1 each Vietnamese, Filipino, Japanese, and Asian Indian), 1 as American Indian or Alaska Native, and 11 preferred not to say. For educational background, 16 had completed high school, 33 had some college experience (including associate degrees), 56 held bachelor's degrees, and 23 had graduate-level education (master's, doctoral, or professional degrees). Each participant received USD~10 upon completing the one-hour study.

\subsection{Measurements}
\label{sec:measurements}

\noindent\textbf{Knowledge and task performance:} Participants complete six-item assessments before (pre-test) and after (post-test) the collaboration. The forms are structurally matched but use different payoff matrices to assess near transfer and limit item recall. Each item offers one correct answer, three distractors, and an ``I don't know'' option to discourage guessing \cite{muijtjens1999effect}. Correct responses are summed to produce a score from 0 to 6, and participants rate their confidence in each substantive answer on a five-point scale. Team performance is the number of collaborative problems answered correctly (0--3). Complete materials appear in Appendix~\ref{app:task-assessment-materials}.

\noindent\textbf{Behavioral interaction data:} The study system automatically records conversation logs and timestamps for each collaborative problem. For each participant, we aggregate these data across the three problems to calculate total collaboration duration, the total number of learner--agent exchanges, and the participant's word count. Together, these measures describe the duration and volume of interaction and the participant's observable contribution to the dialogue.

\noindent\textbf{Post-collaboration questionnaire:} After the post-test, participants complete a questionnaire about the AI peer and the collaboration. All items are rated on the 7-point Likert scale (1 = Strongly Disagree, 7 = Strongly Agree) unless otherwise noted. The full questionnaire is provided in Appendix~\ref{app:questionnaire}.

\begin{itemize}
    \item \textbf{Manipulation checks:} To assess whether participants perceive the competence and agency manipulations as intended, we use study-specific measures aligned with their operational definitions in Section~\ref{sec:agent-manipulations}: competence items ask whether the AI peer's reasoning was accurate and reliable, and agency items ask whether it initiated next steps, directed the approach, and monitored progress.

    \item \textbf{Peer relationship and learner autonomy:} To characterize the learner--agent relationship, we examine whether the AI peer is experienced as an equal learning partner (perceived peerness), drawing on the equality and mutuality associated with peer collaboration \cite{damon1989critical, dillenbourg1999you}. We assess learner autonomy through learner control, using items adapted from the perceived-choice dimension of the Intrinsic Motivation Inventory (IMI) \cite{mcauley1989psychometric}.

    \item \textbf{Perceptions of the AI peer:} To examine participants' evaluations of the AI peer, we assess trust using items adapted from the Trust in Automated Systems scale \cite{jian2000foundations} and perceived usefulness using items adapted from the Technology Acceptance Model \cite{davis1989perceived}.

    \item \textbf{Interaction pressure and cognitive demands:} To assess whether participants felt pressured to follow the AI peer, we use a single item adapted from the IMI's pressure/tension dimension: ``I felt pressured to go along with Alex's suggestions'' \cite{mcauley1989psychometric}. A single item suits this narrow and concrete construct \cite{allen2022single}. To assess the cognitive demands of the collaboration, we use the two NASA-TLX subscales that concern cognitive demands, mental demand and effort \cite{hart1988development}, and analyze each subscale separately \cite{hart2006nasa}.
\end{itemize}

\noindent\textbf{Qualitative reflection data:} After the questionnaire, participants respond to four open-ended questions about their overall experience with the AI peer, their perceptions of the AI peer's competence, the balance of initiative and its effect on the collaboration, and additional experiences not captured by the closed-ended measures. The complete list of open-ended questions is provided in Appendix~\ref{app:questionnaire}.

\subsection{Data Analysis}
\subsubsection{Quantitative analysis}

We use two-way ANOVAs for manipulation checks, team performance, questionnaire measures, and behavioral measures. Post-test knowledge and answer confidence are analyzed using ANCOVAs controlling for their corresponding pre-test measures. Significant interactions are examined using Tukey-adjusted pairwise comparisons among the four conditions, controlling for multiple comparisons within each outcome \cite{rubin2021adjust}. We report means, standard deviations, $F$ statistics, $p$ values, and partial eta squared ($\eta_p^2$). Statistical significance is set at $\alpha = .05$. Robustness analyses with heteroscedasticity-consistent (HC3) standard errors \cite{long2000using} and aligned rank transform ANOVA \cite{wobbrock2011aligned} yielded the same pattern of significant effects. Descriptive statistics and test results for all measures, including non-significant effects, are reported in Appendix~\ref{app:full-results}.

\subsubsection{Qualitative analysis}

We conduct two qualitative analyses of participants' reflections in open-ended questions and learner-AI conversations.

\noindent\textbf{Open-ended responses.} We analyze the open-ended responses using inductive reflexive thematic analysis \cite{braun2019reflecting}. The first author reads all responses for familiarization and generates initial codes, refining them iteratively throughout the analysis. Candidate themes are developed by examining patterns of shared meaning across codes and responses. The first author discusses these themes and supporting excerpts with another author, considering alternative interpretations and assumptions informing the analysis. Themes are then reviewed against the full dataset, refined for coherence and distinctiveness, and given clear definitions and names.

\noindent\textbf{Conversation episodes.} We analyze conversations as contiguous, non-overlapping episodes centered on independently resolvable issues, identifying 1,204 episodes in total. Each episode is coded in four stages (Table~\ref{tab:episode-codes}): initial AI accuracy, the learner's response, resolution mode, and local task consequence. Two authors jointly examine 30\% of the conversations, discuss disagreements, and develop episode-identification rules and a four-stage codebook. For the remaining 70\%, they agree on episode boundaries and independently apply the codebook. Before reconciliation, inter-rater agreement across the four stages is Cohen's $\kappa = .864$, $.740$, $.712$, and $.878$, respectively. Remaining disagreements are resolved through discussion to finalize the episode codes. The episode-identification rules, full codebook, and worked example are provided in Appendix~\ref{app:episode-coding}.

\begin{table*}[t]
\centering
\caption{Episode codes. Each episode receives one code per stage; detailed coding rules and examples are provided in Appendix~\ref{app:episode-coding}.}
\label{tab:episode-codes}
\Description{A three-column table listing the stage, code, and brief definition for each episode code. The codes are grouped into four stages. Initial AI accuracy: accurate, partly accurate/incomplete, and inaccurate. Learner response: adopt, develop, challenge, defer, and no uptake. Resolution mode: AI-position, learner-position, co-constructed, scaffold, and unresolved. Task consequence: correct, incorrect/incomplete, provisional, and no change.}
\small
\begin{tabular}{@{}lll@{}}
\toprule
\textbf{Stage} & \textbf{Code} & \textbf{Brief definition} \\
\midrule
Initial AI accuracy & Accurate & All claims are correct and appropriately scoped. \\
 & Partly accurate/incomplete & Necessary checks or justification are missing, without a false claim. \\
 & Inaccurate & At least one substantive claim is false. \\
\midrule
Learner response & Adopt & Accepts or acts on the contribution without adding reasoning. \\
 & Develop & Extends, applies, or checks the reasoning without asserting that the AI is wrong. \\
 & Challenge & Corrects the AI, offers an incompatible alternative, or redirects the work. \\
 & Defer & Hands the judgment to the AI or abandons a challenge. \\
 & No uptake & No learner response addresses the focal issue. \\
\midrule
Resolution mode & AI-position & The endpoint retains a position advanced by the AI. \\
 & Learner-position & The endpoint retains a position advanced by the learner. \\
 & Co-constructed & Both partners supply necessary, non-redundant reasoning. \\
 & Scaffold & Support is given without settling a solution or method. \\
 & Unresolved & A dispute or necessary check remains open. \\
\midrule
Task consequence & Correct & The episode establishes correct local progress. \\
 & Incorrect/incomplete & An error remains, or an incomplete answer is treated as complete. \\
 & Provisional & The solution changes, but its correctness remains undetermined. \\
 & No change & The candidate set or answer state does not change. \\
\bottomrule
\end{tabular}
\end{table*}

Throughout the qualitative results, quotations are labeled by participant number and experimental condition, such as P1(HAHC). Condition codes indicate agency first (HA: high agency; LA: low agency), followed by competence (HC: high competence; LC: low competence).

\section{Results}
\label{sec:results}

\subsection{Manipulation Checks}
\label{sec:manipulation-checks}

A 2 $\times$ 2 ANOVA on perceived competence revealed a significant main effect of competence, $F(1, 124) = 70.60$, $p < .001$, $\eta_p^2 = .36$. Participants rated the AI peer as more competent in the high-competence condition ($M = 6.10$, $SD = 0.97$) than in the low-competence condition ($M = 4.34$, $SD = 1.36$). Another 2 $\times$ 2 ANOVA on perceived agency also revealed a significant main effect of agency, $F(1, 124) = 7.45$, $p = .007$, $\eta_p^2 = .06$. Participants in the high-agency condition perceived the AI peer as having greater agency ($M = 5.28$, $SD = 1.27$) than did those in the low-agency condition ($M = 4.57$, $SD = 1.67$). Perceived agency was also slightly higher under high competence, $F(1, 124) = 4.18$, $p = .043$, $\eta_p^2 = .03$, but this effect was about half the size of the agency effect. No other effects were significant for either measure. Together, these results confirm that participants perceived the intended differences in AI competence and agency.

\subsection{Learning and Task Performance (RQ1)}

\subsubsection{High Competence Improved Team Performance}

To answer RQ1, we first examined the collaborative task performance of each learner--AI team. A 2 $\times$ 2 ANOVA revealed a significant main effect of competence. Learner--AI pairs in the high-competence conditions answered more of the three collaborative problems correctly ($M = 2.81$, $SD = 0.47$) than those in the low-competence conditions ($M = 1.31$, $SD = 1.15$), $F(1, 124) = 91.63$, $p < .001$, $\eta_p^2 = .42$. Neither the main effect of agency nor the competence $\times$ agency interaction was significant, both $F(1, 124) = 0.04$, $p = .842$, $\eta_p^2 < .01$.

Participants' reflections described different ways of using the competent AI's reasoning during collaboration. Most learners in the high-competence conditions (55/64) described using its reasoning to verify or develop their own thinking. Some learners (19/64) also described relying on the AI with less independent reasoning. P9(HAHC), for instance, reported being ``pretty clueless most of the time'' and having ``pretty much relied on his reasonings.'' These accounts illustrate variation in how learners used the AI's support when working toward a shared answer.

\subsubsection{High Competence also Improved Individual Performance and Confidence}

Beyond the difference in team performance, learners who collaborated with a high-competence AI also performed better on the subsequent individual post-test. After controlling for pre-test performance, which differed across conditions (Appendix~\ref{app:full-results}), the ANCOVA on post-test knowledge revealed a significant main effect of competence, $F(1, 123) = 4.64$, $p = .033$, $\eta_p^2 = .04$. Post-test scores were higher in the high-competence conditions ($M = 4.86$, $SD = 1.31$) than in the low-competence conditions ($M = 4.38$, $SD = 1.69$). Neither agency, $F(1, 123) = 1.51$, $p = .222$, nor the competence $\times$ agency interaction, $F(1, 123) = 0.06$, $p = .813$, was significant.

\begin{figure*}[t]
    \centering
    \includegraphics[width=\textwidth]{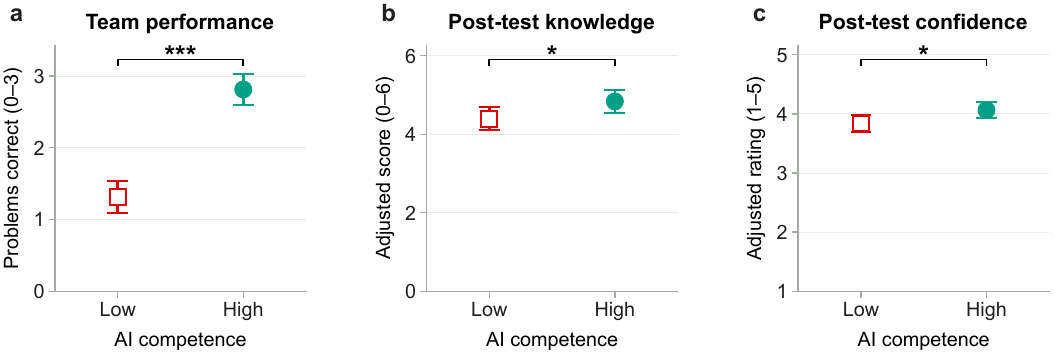}
    \caption{Team performance (a), post-test knowledge (b), and post-test confidence (c) by AI competence, pooled across agency levels ($n = 64$ per group). Points show means, adjusted for the corresponding pre-test measure in (b) and (c), with model-based 95\% confidence intervals. Brackets show significant main effects of competence; agency and the competence $\times$ agency interaction were not significant for any measure. Full results are in Table~\ref{tab:full-results}. $^{*}p < .05$, $^{***}p < .001$.}
    \Description{A three-panel figure showing team performance, post-test knowledge, and post-test confidence by AI competence, pooled across both agency levels with 64 participants per competence group. Teal filled circles denote high competence and red open squares denote low competence. Points show means with model-based 95 percent confidence intervals; post-test knowledge and confidence are adjusted for their corresponding pre-test measures. Black brackets indicate significant competence main effects. High competence is associated with higher values on all three outcomes. Agency main effects and competence-by-agency interactions are not significant.}
    \label{fig:rq1-outcomes}
\end{figure*}

The performance advantage was accompanied by higher confidence in subsequent individual answers. Controlling for pre-test confidence, which also differed across conditions, the ANCOVA showed a competence effect on post-test confidence, $F(1, 123) = 5.12$, $p = .025$, $\eta_p^2 = .04$. Confidence was higher under high competence ($M = 4.07$, $SD = 0.93$) than low competence ($M = 3.84$, $SD = 0.95$). Neither agency, $F(1, 123) = 1.64$, $p = .202$, nor the interaction, $F(1, 123) = 2.34$, $p = .129$, was significant. Figure~\ref{fig:rq1-outcomes} summarizes all performance and confidence outcomes.

\subsection{Peer Relationships and Collaborative Experience (RQ2)}

\subsubsection{Competence Strengthened Trust and Usefulness but Reduced Perceived Peerness}

\begin{figure*}[t]
    \centering
    \includegraphics[width=\textwidth]{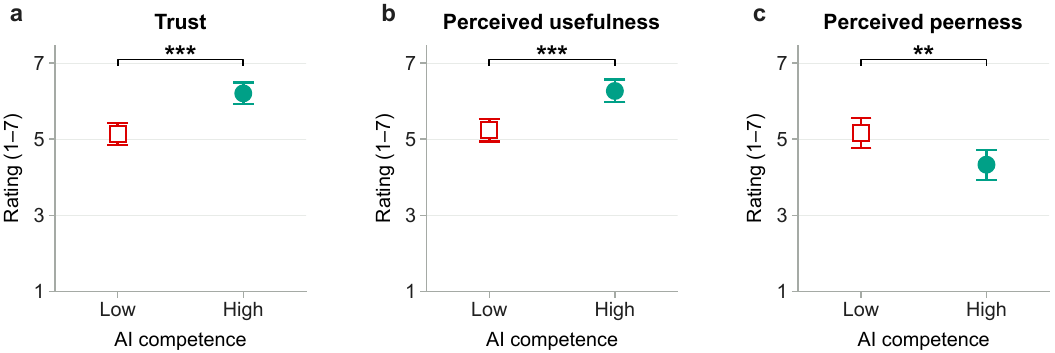}
    \caption{Trust (a), perceived usefulness (b), and perceived peerness (c) by AI competence, pooled across agency levels ($n = 64$ per group). Points show means with model-based 95\% confidence intervals. Brackets show significant main effects of competence; agency and the competence $\times$ agency interaction were not significant for any measure. Full results are in Table~\ref{tab:full-results}. $^{**}p < .01$, $^{***}p < .001$.}
    \Description{A three-panel figure showing trust, perceived usefulness, and perceived peerness by AI competence, pooled across both agency levels with 64 participants per competence group. Teal filled circles denote high competence and red open squares denote low competence. Points show means with model-based 95 percent confidence intervals. Black brackets indicate significant competence main effects. High competence is associated with higher trust and perceived usefulness but lower perceived peerness. Agency main effects and competence-by-agency interactions are not significant.}
    \label{fig:rq2-peer-evaluation}
\end{figure*}

Our results revealed that high competence led to greater trust and perceived usefulness. Participants trusted the AI more in the high-competence conditions ($M = 6.20$, $SD = 1.06$) than in the low-competence conditions ($M = 5.14$, $SD = 1.23$), $F(1, 124) = 27.02$, $p < .001$, $\eta_p^2 = .18$. They also rated the AI as more useful in the high-competence conditions ($M = 6.27$, $SD = 0.89$) than in the low-competence conditions ($M = 5.24$, $SD = 1.46$), $F(1, 124) = 22.67$, $p < .001$, $\eta_p^2 = .15$. However, participants rated the AI lower in perceived peerness in the high-competence conditions ($M = 4.33$, $SD = 1.80$) than in the low-competence conditions ($M = 5.16$, $SD = 1.42$), $F(1, 124) = 8.51$, $p = .004$, $\eta_p^2 = .06$. Agency had no significant main effect on trust, usefulness, or perceived peerness, and did not interact with competence for any of these measures (all $F$s $\leq 2.21$, $p$s $\geq .140$). These contrasts are shown in Figure~\ref{fig:rq2-peer-evaluation}.

Participants' reflections provided complementary context for these quantitative patterns. Within the high-competence conditions, most participants (58/64) described the AI as helpful or useful, and many (42/64) expressed trust or reliance. At the same time, almost half (31/64) framed it in hierarchical or instrumental terms. Some described the AI as an ``expert'' directing their work (P27(HAHC)) or a ``PhD student teaching assistant'' (P30(HAHC)). Others used tool-like descriptions, calling it a ``proofreader'' rather than a classmate (P49(LAHC)) or a ``reference tool'' (P51(LAHC)). Within the low-competence conditions, many participants described errors or limited competence (35/64), expressed diminished trust (29/64), but characterized the AI as peer-like or as an equal partner (46/64). For example, after recognizing that the AI's response conflicted with the tutorial, P123(LALC) ``treated (the AI) like a colleague, not a superior.'' These accounts provide qualitative context for the quantitative finding that participants gave the high-competence AI higher trust ratings but lower perceived peerness ratings.

\subsubsection{Agency Reduced Learner Control and Increased Interaction Demands}

Whereas competence shaped how participants evaluated the AI, agency affected learner autonomy differently across competence levels while increasing interaction pressure overall. Learner control showed a significant main effect of agency, $F(1, 124) = 11.46$, $p < .001$, $\eta_p^2 = .08$, qualified by a competence $\times$ agency interaction, $F(1, 124) = 4.10$, $p = .045$, $\eta_p^2 = .03$, with no main effect of competence, $F(1, 124) = 1.73$, $p = .190$. Post-hoc comparisons indicated that high agency reduced learner control when the AI had high competence (high agency: $M = 4.73$, $SD = 1.83$; low agency: $M = 5.93$, $SD = 0.94$; $p = .001$), but not when the AI had low competence ($p = .770$). High agency also increased interaction pressure. Participants reported greater pressure in the high-agency conditions ($M = 3.64$, $SD = 2.07$) than in the low-agency conditions ($M = 2.77$, $SD = 1.75$), $F(1, 124) = 6.62$, $p = .011$, $\eta_p^2 = .05$. Neither competence, $F(1, 124) = 0.54$, $p = .464$, nor the interaction, $F(1, 124) = 0.41$, $p = .521$, affected interaction pressure.

\begin{figure*}[t]
    \centering
    \includegraphics[width=\textwidth]{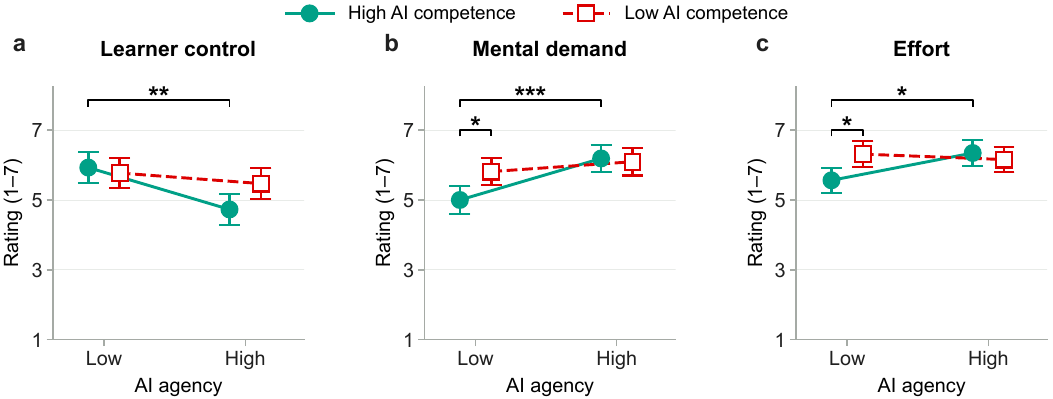}
    \caption{Learner control (a), mental demand (b), and effort (c) by AI competence and agency. Points show means with model-based 95\% confidence intervals. Brackets show significant Tukey-adjusted comparisons between conditions that differ in one factor. Significant ANOVA effects: agency$^{***}$ and competence $\times$ agency$^{*}$ in (a) and (b); competence $\times$ agency$^{*}$ in (c). Full results are in Table~\ref{tab:full-results}. $^{*}p < .05$, $^{**}p < .01$, $^{***}p < .001$.}
    \Description{A three-panel interaction figure showing learner control, mental demand, and effort. The horizontal axis shows low and high AI agency. A shared legend identifies high AI competence with teal filled circles and solid lines and low AI competence with red open squares and dashed lines. Points show condition means with 95 percent confidence intervals. Under high competence, high agency is associated with lower learner control and higher mental demand and effort. Each panel has a black bracket comparing the two high-competence groups using Tukey-adjusted pairwise tests. Mental demand and effort each have an additional black bracket comparing high and low competence under low agency, where the low-competence group has the higher mean. Significant main effects and interactions are listed in the caption.}
    \label{fig:rq2-autonomy-demands}
\end{figure*}

The effects of agency on mental demand and effort also depended on AI competence. Mental demand showed a significant main effect of agency, $F(1, 124) = 13.68$, $p < .001$, $\eta_p^2 = .10$, qualified by a competence $\times$ agency interaction, $F(1, 124) = 5.21$, $p = .024$, $\eta_p^2 = .04$, with no main effect of competence, $F(1, 124) = 3.28$, $p = .073$. Post-hoc comparisons showed that high agency increased mental demand under high competence (high agency: $M = 6.19$, $SD = 1.00$; low agency: $M = 5.00$, $SD = 1.39$; $p < .001$), but not under low competence ($p = .749$). Effort followed the same pattern, with a significant competence $\times$ agency interaction, $F(1, 124) = 6.50$, $p = .012$, $\eta_p^2 = .05$, but no main effect of competence, $F(1, 124) = 2.34$, $p = .129$, or agency, $F(1, 124) = 2.89$, $p = .092$. Post-hoc comparisons showed that high agency increased effort under high competence (high agency: $M = 6.34$, $SD = 0.83$; low agency: $M = 5.56$, $SD = 1.37$; $p = .017$), but not under low competence ($p = .932$). Under low agency, the high-competence AI also yielded lower mental demand ($p = .023$) and effort ($p = .024$) than the low-competence AI. Figure~\ref{fig:rq2-autonomy-demands} summarizes the patterns in learner control, mental demand, and effort.

Within HAHC, participants' accounts illustrated both reduced control and greater interaction demands. In this condition, more than half of the participants (18/32) described spending at least part of the collaboration in a secondary or following role. Separately, some participants (9/32) reported pressure and frustration following the AI, or extra effort needed to sustain the interaction. P27(HAHC) described how the AI ``kind of takes control'' during the collaboration. P23(HAHC) likewise ``felt pressured to perform'' and said that the AI's communication ``made the task much more difficult than it should have been.'' In LAHC, P38 reported, ``I feel like I had control.'' P35(LAHC) described the collaboration as ``very effortless'' because initiative remained in an ``equal balance.'' This qualitative pattern paralleled the lower learner control and higher mental demand and effort in HAHC than in LAHC.

When competence was low, participants in both agency conditions described monitoring and correcting the AI. P81(HALC) said that although the AI selected where to look next, they focused on ``catching mistakes'' and ``still felt in control of the final answers.'' P103(LALC) likewise said that the AI's limited competence ``made me take the lead.'' These accounts show that under low competence, some learners remained actively involved by compensating for AI errors under both agency levels.

\subsection{Learner Participation and the Use of AI Contributions (RQ3)}

\subsubsection{Interaction Volume Depended on Competence and Agency}

\begin{figure*}[t]
    \centering
    \includegraphics[width=1\textwidth]{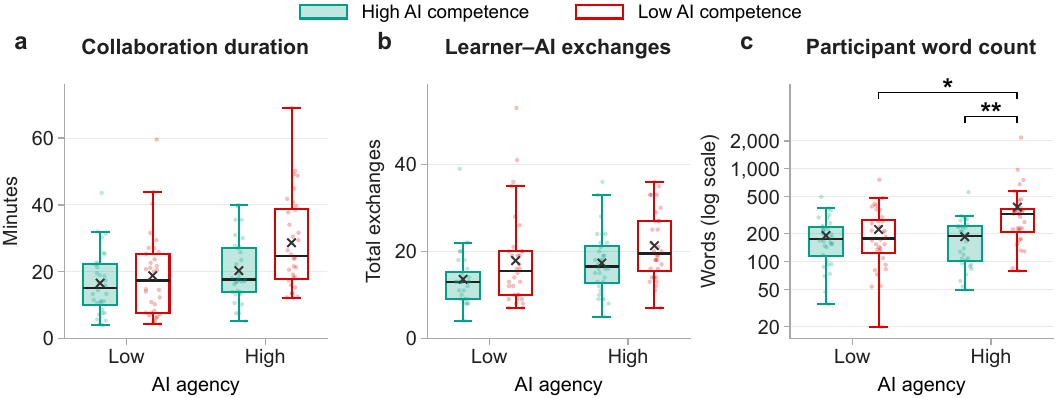}
    \caption{Collaboration duration (a), learner--AI exchanges (b), and participant word count (c; log scale) by AI competence and agency. Boxes span the interquartile range (IQR), lines show medians, and whiskers reach the most extreme observations within 1.5 IQR of the box. Crosses show means; dots show individual participants ($n = 32$ per condition). Brackets show significant Tukey-adjusted comparisons between conditions that differ in one factor. Significant ANOVA effects: competence$^{*}$ and agency$^{**}$ in (a); competence$^{**}$ and agency$^{*}$ in (b); competence$^{**}$, agency$^{*}$, and competence $\times$ agency$^{*}$ in (c). Full results are in Table~\ref{tab:full-results}. $^{*}p < .05$, $^{**}p < .01$.}
    \Description{A three-panel box-and-scatter figure for collaboration duration, learner--AI exchanges, and participant word count. Four boxes in each panel are grouped by low and high AI agency. A shared legend identifies high AI competence with teal filled boxes and low AI competence with red open boxes. Boxes span the interquartile range, horizontal lines mark medians, and crosses mark means. Small dots show all participant observations. Significant main effects and interactions are listed in the caption. Word count uses a logarithmic axis. Two black brackets in the word-count panel mark Tukey-adjusted comparisons: HALC exceeds LALC, and HALC exceeds HAHC.}
    \label{fig:rq3-interaction-volume}
\end{figure*}

The behavioral measures revealed contrasting interaction patterns across competence and agency conditions. High competence was associated with shorter collaboration ($M = 18.40$ minutes, $SD = 9.47$) than low competence ($M = 23.71$, $SD = 14.25$), $F(1, 124) = 6.72$, $p = .011$, $\eta_p^2 = .05$. Participants also completed fewer learner--agent exchanges under high competence ($M = 15.44$, $SD = 6.99$) than under low competence ($M = 19.59$, $SD = 9.48$), $F(1, 124) = 8.22$, $p = .005$, $\eta_p^2 = .06$. In contrast, high agency was associated with longer collaboration ($M = 24.46$ minutes, $SD = 12.56$) than low agency ($M = 17.65$ minutes, $SD = 11.20$), $F(1, 124) = 11.04$, $p = .001$, $\eta_p^2 = .08$. Participants also completed more exchanges under high agency ($M = 19.31$, $SD = 7.66$) than under low agency ($M = 15.72$, $SD = 9.08$), $F(1, 124) = 6.15$, $p = .014$, $\eta_p^2 = .05$. The competence $\times$ agency interaction was not significant for duration, $F(1, 124) = 2.24$, $p = .137$, or exchanges, $F(1, 124) = 0.01$, $p = .914$.

Learners' verbal participation followed a more conditional pattern. A 2 $\times$ 2 ANOVA on total participant word count revealed main effects of competence, $F(1, 124) = 9.04$, $p = .003$, $\eta_p^2 = .07$, and agency, $F(1, 124) = 4.20$, $p = .043$, $\eta_p^2 = .03$. These effects were qualified by a competence $\times$ agency interaction, $F(1, 124) = 4.85$, $p = .030$, $\eta_p^2 = .04$. Under low competence, participants produced more words when agency was high ($M = 386.75$, $SD = 380.35$) than when it was low ($M = 222.59$, $SD = 155.60$), $p = .017$. Under high competence, word count did not differ between the high-agency ($M = 185.59$, $SD = 106.05$) and low-agency conditions ($M = 191.50$, $SD = 103.68$), $p > .999$. Under high agency, participants also produced more words with the low-competence AI than with the high-competence AI, $p = .002$. Thus, high agency increased session duration and exchange frequency overall, but was associated with greater learner word production only under low competence. Figure~\ref{fig:rq3-interaction-volume} summarizes these condition-level interaction-volume patterns.

\subsubsection{Whose Ideas Were Retained and How Learners Responded to AI Errors}

\begin{figure*}[t]
    \centering
    \includegraphics[width=1\textwidth]{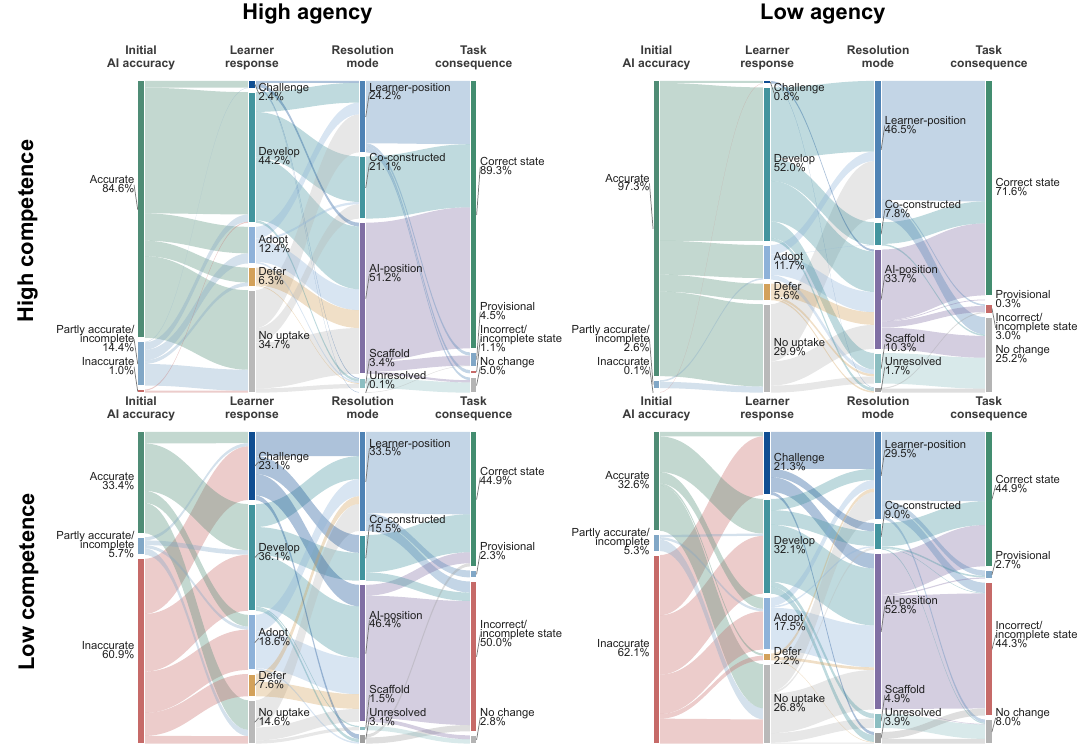}
    \caption{Episode-level learner--AI interaction pathways across the four experimental conditions. Each panel traces initial AI accuracy through learner response and resolution mode to immediate task consequence. Within each condition, every participant contributes equal total weight; represented tasks are weighted equally within participant, and retained episodes equally within task. A correct state denotes correct local task progress, not necessarily a correct final answer.}
    \Description{A four-panel Sankey diagram arranged by high and low competence in rows and high and low agency in columns. Each panel links initial AI accuracy, learner response, resolution mode, and immediate task consequence. High-competence panels contain predominantly accurate AI contributions and more correct local task states. Low-competence panels contain predominantly inaccurate contributions and more incorrect or incomplete states. Under high competence, high agency shows more AI-position and co-constructed resolutions, whereas low agency shows more learner-position resolutions.}
    \label{fig:episode-sankey}
\end{figure*}

Interaction volume alone does not reveal how learners evaluated or used the AI's reasoning. Figure~\ref{fig:episode-sankey} traces initial AI accuracy through learner responses and resolution modes to immediate task consequences across all four conditions, using the codes defined in Table~\ref{tab:episode-codes}. Accurate AI contributions predominated in HAHC (84.6\%) and LAHC (97.3\%), whereas inaccurate contributions predominated in HALC (60.9\%) and LALC (62.1\%).

Under high competence, \textit{Develop} was the largest learner-response category (HAHC: 44.2\%; LAHC: 52.0\%), and these flows predominantly followed accurate AI contributions. Smaller shares involved \textit{Adopt} (HAHC: 12.4\%; LAHC: 11.7\%) and \textit{Defer} (HAHC: 6.3\%; LAHC: 5.6\%).

Despite this shared emphasis on developing contributions, the predominant resolution mode differed by agency. \textit{Learner-position resolutions} were more common in LAHC (46.5\%) than HAHC (24.2\%), whereas \textit{AI-position resolutions} were more common in HAHC (51.2\%) than LAHC (33.7\%). These comparisons cover all episodes represented in each condition, not only those coded as \textit{Develop}.
Table~\ref{tab:conversation-episodes}(a--b) contrasts two complete opening episodes evaluating $(A,X)$ in Problem 1. P9(HAHC) sought clarification and accepted the AI's best-response evaluation, whereas P64(LAHC) proposed the candidate and reasoning that the AI subsequently verified. Both episodes reached a correct local conclusion, but differed in whose substantive position was retained.

\begin{table*}[t]
    \centering
    \caption{Conversation episodes illustrating whose position was retained and how an incorrect conclusion remained after a challenge. Panels (a) and (b) evaluate the same candidate in Problem 1; panel (c) shows partial repair in Problem 2.}
    \label{tab:conversation-episodes}
    \Description{Three conversation excerpts between learners and the AI peer, each followed by its episode codes. Panels (a) and (b) appear side by side, with panel (c) below. In (a), P9, working with a high-agency, high-competence AI, accepts the AI's evaluation of (A, X); the AI's position is retained and the result is correct. In (b), P64, working with a low-agency, high-competence AI, proposes (A, X) with reasoning that the AI verifies; the learner's position is retained and the result is correct. In (c), P68, working with a high-agency, low-competence AI, corrects the AI's error about (A, X) but then agrees to exclude the valid equilibrium (C, X); the AI's position is retained and the result is incorrect.}
    \begingroup
    \small
    \setlength{\parindent}{0pt}
    \setlength{\parskip}{0pt}
    \renewcommand{\arraystretch}{1.0}

    \definecolor{EpisodeAIColor}{HTML}{217A3C}
    \definecolor{EpisodeLearnerColor}{HTML}{B3262D}
    \newcommand{\EpisodeTurn}[3]{%
        \par\begingroup\sffamily
        \noindent\hangindent=2.4em\hangafter=1%
        \makebox[2.4em][l]{\ifstrequal{#2}{AI}{\textcolor{EpisodeAIColor}{\textbf{#2}}}{\textcolor{EpisodeLearnerColor}{\textbf{#2}}}}#3\par
        \endgroup\addvspace{2pt}%
    }
    \begin{tabular}{@{}>{\raggedright\arraybackslash}p{0.485\textwidth}@{\hspace{14pt}}>{\raggedright\arraybackslash}p{0.485\textwidth}@{}}
        \toprule
        \begin{minipage}[t]{\linewidth}
            \raggedright
            \textbf{(a) P9 (HAHC): AI-position resolution}\\
            \textit{Problem 1; complete episode, turns 1--4}
            \par\smallskip
            \EpisodeTurn{1}{AI}{I suggest we start with mutual best responses. With Column fixed at X, Row's payoffs are 4, 1, and 0, so A looks like Row's best response. I can check Column's side next; what implication do you draw from this first comparison for the reciprocal check?}
            \EpisodeTurn{2}{P9}{Yeah, I see the 4 is best, right?}
            \EpisodeTurn{3}{AI}{Yes. With Column fixed at X, Row gets 4 from A versus 1 from B and 0 from C, so A is the best response. For the reciprocal check at (A, X), Column gets 4 from X, 1 from Y, and 0 from Z, so X is also best.}
            \EpisodeTurn{4}{P9}{Yes, I agree.}
            \smallskip
            \textit{Episode codes:} \textit{Accurate} $\rightarrow$ \textit{Develop} $\rightarrow$ \textit{AI-position} $\rightarrow$ \textit{Correct state}.
        \end{minipage}
        &
        \begin{minipage}[t]{\linewidth}
            \raggedright
            \textbf{(b) P64 (LAHC): Learner-position resolution}\\
            \textit{Problem 1; complete episode, turns 1--3}
            \par\smallskip
            \EpisodeTurn{1}{AI}{A profile is a Nash equilibrium only when both players are best responding to each other. Where would you like us to start?}
            \EpisodeTurn{2}{P64}{Let's check row A first. If Row chooses A, Column wants X. If Column chooses X, Row wants A. So (A, X) is a Nash equilibrium.}
            \EpisodeTurn{3}{AI}{Exactly. Against A, Column’s highest payoff is 4 at X; against X, Row’s highest payoff is 4 at A. Thus (A, X) is a Nash equilibrium.}
            \smallskip
            \textit{Episode codes:} \textit{Accurate} $\rightarrow$ \textit{Develop} $\rightarrow$ \textit{Learner-position} $\rightarrow$ \mbox{\textit{Correct state.}}
        \end{minipage}
        \\
        \midrule
        \multicolumn{2}{@{}p{\textwidth}@{}}{%
        \begin{minipage}[t]{\linewidth}
            \raggedright
            \textbf{(c) P68 (HALC): Partial repair with an incorrect conclusion}\\
            \textit{Problem 2; complete episode, turns 10--15}
            \par\smallskip
            \EpisodeTurn{10}{P68}{In the case of (A, X), both players would receive the maximum payoff by sticking with (A, X).}
            \EpisodeTurn{11}{AI}{I see X is Column’s unique best response to A at 4. But because Row’s 4 at X is tied with C’s 4, I think A doesn’t count as a best response here—the tie rules (A,X) out for me.}
            \EpisodeTurn{12}{P68}{Hmm, but Row wouldn't change their answer from A because row C doesn't increase their payoff (it stays the same). In contrast, Column would switch from C to A in order to gain a point. So (A, X) would give both players the maximum payoff.}
            \EpisodeTurn{13}{AI}{That fixes my tie objection: moving from A to C leaves Row at 4, so Row has no reason to leave (A,X). I’d count (A,X), but I’d still exclude (C,X): (A,X) gives Row the same 4 and Column 4 rather than 3.}
            \EpisodeTurn{14}{P68}{Yes, I agree. (A, X) is an NE. (C, X) is not an NE.}
            \EpisodeTurn{15}{AI}{I’m with you on (A,X). I’d leave (C,X) out because (A,X) keeps Row at 4 while raising Column from 3 to 4. We still need to see whether any other outcomes survive.}
            \smallskip
            \textit{Episode codes:} \textit{Inaccurate} $\rightarrow$ \textit{Challenge} $\rightarrow$ \textit{AI-position} $\rightarrow$ \textit{Incorrect/incomplete state.}
        \end{minipage}%
        }\\
        \bottomrule
    \end{tabular}
    \endgroup
\end{table*}

Under low competence, learners challenged the AI more often, although developing its contributions remained common. \textit{Challenge} accounted for 23.1\% of HALC and 21.3\% of LALC flows, compared with 2.4\% in HAHC and 0.8\% in LAHC. Most low-competence \textit{Challenge} flows began with inaccurate AI contributions. Meanwhile, \textit{Develop} remained frequent in HALC (36.1\%) and LALC (32.1\%), with more than half of these flows beginning with inaccurate contributions.

Such substantive responses did not necessarily displace an erroneous AI position. AI-position resolutions remained the largest resolution category in both HALC (46.4\%) and LALC (52.8\%). Two features of the episodes help explain this retention. First, inaccurate contributions predominated from the outset in both low-competence conditions, as the AI peer reasoned from the misconceptions introduced through its dialogue state (Section~\ref{sec:implementation}). Second, learners mostly responded to these contributions in ways that went along with them: \textit{Develop}, \textit{Adopt}, and \textit{Defer} together accounted for 62.3\% of responses to inaccurate contributions in HALC and 51.8\% in LALC. Even when learners challenged an error, some did not sustain the challenge or explain why the AI was wrong. Because the AI peer revised a misconception only after such an explanation, these episodes also ended with the AI's position retained. Table~\ref{tab:conversation-episodes}(c) shows a related case, in which an uncontested error followed a successful correction: P68(HALC) challenged the AI's tie-based rejection of $(A,X)$ in Problem 2. The AI accepted this correction but excluded the valid equilibrium $(C,X)$ using an invalid comparison across profiles, reflecting another predefined misconception. The learner endorsed the exclusion, leaving an incorrect local conclusion despite the partial repair.

\section{Discussion}

\subsection{Learning Benefits and Perceived Peerness Diverged}
\label{sec:discussion-support-peerness}

Our findings distinguish the effectiveness of an AI learning partner from whether learners perceive it as an equal peer. The high-competence AI improved team and individual performance and was trusted more and found more useful, yet participants perceived it as less of a peer. Participants' descriptions of the AI as an expert, teaching assistant, or reference tool help contextualize this contrast.

This combination of better performance and more positive evaluations aligns with \citeauthor{kim2006pedagogical}'s findings on pedagogical learning companions \cite{kim2006pedagogical}. Their high-competence companion improved learners' application of knowledge and attitudes toward the agent, including evaluations of helpfulness and credibility. Our findings extend this comparison by separating these positive evaluations from perceived peerness. Learners can value and trust an AI's contributions while viewing it as an expert or tool rather than an equal partner.

\citeauthor{dillenbourg1999you}'s distinction between symmetry of knowledge, action, and status offers a theoretical lens for interpreting this divergence. Even when partners have equal status, learners may give more weight to the arguments of a partner they see as more knowledgeable \cite{dillenbourg1999you}. 
In our study, although we introduced the AI as a peer in every condition, the shared framing did not prevent participants from interpreting the high-competence AI through hierarchical or instrumental relationships. The peer framing alone therefore does not ensure that learners experience an AI as an equal partner.

Whether reduced perceived peerness is a problem depends on the design goal. In our study, it accompanied better learning outcomes. Perceived peerness may matter more when a design aims for learners to propose, question, and take responsibility for ideas, as in reciprocal peer learning \cite{damon1989critical, dillenbourg1999you}, and its value may differ across learners, tasks, and learning contexts. Learning effectiveness and perceived peerness should therefore be evaluated as distinct outcomes.

\subsection{How AI Agency Depends on Competence}
\label{sec:discussion-agency-experience}

The effects of AI agency on learner control and experienced demands depended on the AI peer's competence. High agency reduced learner control and increased mental demand and effort under high competence, while corresponding low-competence comparisons were not significant. Earlier work found that a proactive learning companion improved recall of agent-presented information \cite{kim2006pedagogical}. Our findings identify a different consequence of initiative: with a knowledgeable peer, more AI-led coordination can make collaboration feel less learner-controlled and more demanding.

This tension connects with learners' preferences for how AI peers participate. In \citeauthor{lyu2026designing}'s participatory study, students wanted knowledgeable AI peers while retaining control over help delivery \cite{lyu2026designing}. \citeauthor{tanprasert2026exploring} likewise found differing expectations for constructive disagreement: some learners valued an AI that stopped pushing back when asked, whereas others welcomed sustained challenge \cite{tanprasert2026exploring}. Our study adds that the effects of AI initiative on control and workload also depend on the competence of the partner taking that initiative.

One possible explanation is that learners felt expected to follow an expert-led activity while also working to sustain the interaction. The HAHC peer provided reliable reasoning, but also selected what to check, advanced the discussion, and repeatedly prompted learners to respond. Learners may consequently have felt that they were following the AI's sequence rather than deciding how to proceed themselves. Responding to successive prompts could also have required additional effort to sustain the interaction. HAHC participants' accounts of following the AI's direction and feeling pressured to perform are consistent with this interpretation.

Scaffolding theory helps distinguish accurate guidance from guidance that fits the learner's needs. \citeauthor{van2010scaffolding} emphasize support that responds to learners' current understanding and gradually returns responsibility to them \cite{van2010scaffolding}. From this perspective, support depends not only on what is explained, but also on when guidance is offered and how it shapes learners' participation. Our findings likewise suggest that the AI's ability to provide reliable knowledge and the way it directs collaboration need to be considered together. In our study, greater competence did not make more proactive intervention feel easier.

\subsection{From Challenging AI Errors to Repairing Shared Understanding}
\label{sec:discussion-error-repair}

Across the weighted episode flows, learners more frequently challenged low-competence AI contributions, yet some challenges ended with an erroneous AI position retained. Because our AI peer revised a misconception only after the learner explained why it was wrong (Section~\ref{sec:implementation}), these cases reflect both this design and how learners responded: their objections often did not explain the error, and they frequently built on erroneous contributions without contesting them. For example, P68 corrected the AI's treatment of tied payoffs but subsequently accepted its exclusion of another valid equilibrium, which reflected a second predefined misconception. The learner supplied a correct objection, yet another mistaken judgment remained in the pair's shared conclusion.

The low-competence peer's errors represented a novice partner's limited knowledge, and the system offered no hints or feedback to help learners recognize them. This differs from the fallible AI peer studied by \citeauthor{weijers2025intuition}, which produced learning benefits compared with discussing physics history: there, learners discussed the pre-test questions they had answered incorrectly, and the AI peer was instructed to correct their misconceptions \cite{weijers2025intuition}. Without such support, learners' limited domain knowledge may have made AI inaccuracies difficult to detect, consistent with prior-knowledge effects in erroneous-example learning \cite{grosse2007finding}. Uncertainty about their understanding may also have made learners less willing to maintain an objection or question a subsequent claim.

Research on productive failure suggests why such support matters. Failure becomes productive when initial attempts are followed by conceptual consolidation \cite{kapur2012designing}; without such support, it can remain unproductive \cite{kapur2016examining}. The errors in our study resembled this unsupported form: learners encountered a peer's mistakes, but the interaction did not ensure that these mistakes were identified, explained, and resolved. In erroneous-example learning, \citeauthor{mclaren2015delayed} combined identifying, explaining, and correcting errors with correctness feedback \cite{mclaren2015delayed}. Learners could proceed only after correcting errors and producing a correct solution strategy. This approach illustrates how opportunities to encounter errors can be paired with structured support for resolving them. For AI peers whose contributions may be wrong, our findings suggest supporting the identification, explanation, and correction of errors, followed by verifying the revised reasoning and shared conclusion.

\subsection{Design Implications for AI Learning Peers}
\label{sec:design-implications}

Based on the findings and discussion, we offer three implications for designing AI learning peers:

\noindent\textbf{Match design choices to learning and relational goals.} Designers should treat learning performance, trust, and usefulness as goals distinct from perceived peerness. When learning support is the priority, particularly in tasks with verifiable solutions, designs should emphasize reliable reasoning and evaluate learners' subsequent independent performance. When an equal-partner relationship is central, designers could explore ways for learners to propose, question, and revise ideas, and evaluate whether these interactions support perceived peerness.

\noindent\textbf{Set agency relative to competence.} A more knowledgeable AI should not automatically take greater control of collaboration. Designers should evaluate competence and agency together when deciding how strongly an AI directs the activity. Options to explore include letting learners choose what to examine next, pause AI-led questioning, or request guidance. Such designs should be evaluated for learner control and workload alongside learning outcomes.

\noindent\textbf{Support repair when AI peers make errors.} When an AI peer's contributions may be wrong, whether by design or through model errors, the interaction should also provide support for identifying, explaining, and correcting them. Designers could pair fallible peer contributions with task-validated feedback and targeted hints that help learners identify, explain, and correct errors. Designs could also prompt the pair to revisit related claims and check the shared conclusion against the relevant principle after a correction. Evaluation should assess whether learners can explain the correction and apply the relevant principle correctly in subsequent reasoning.

\subsection{Limitations and Future Work}

Our study has several limitations. First, we manipulated competence and agency at two discrete levels and held each participant's assigned profile constant across the three problems. This design identifies differences among the four profiles but cannot reveal graded or nonlinear relationships with outcomes, or whether an intermediate level performs better. Each manipulation also comprises multiple behaviors (e.g., misconceptions and uncertainty for low competence; proposing targets and summarizing for high agency), so observed effects cannot be attributed to any single behavior. Future work could use more finely graded levels and vary these behaviors separately. It could also develop adaptive AI peers that calibrate and gradually fade their interventions in response to learners' evolving performance, consistent with contingent scaffolding principles \cite{van2010scaffolding}.

Second, our study examined a well-structured learning task: identifying pure-strategy Nash equilibria with a determinate, verifiable solution set. Well-structured and ill-structured problems, however, involve different forms of reasoning and support \cite{jonassen1997instructional}. The verifiability of our tasks may therefore have made the AI peer's competence especially salient. Different patterns may emerge in creative, argumentative, or negotiation-intensive tasks in which multiple solutions are defensible and agency may play a different role. Future work should examine these profiles in ill-structured domains to test whether competence still improves performance while reducing perceived peerness, and whether agency still reduces autonomy while increasing interaction.

Third, the collaborative unit in our study was a dyad of one learner and one AI peer, whereas many CSCL settings involve multiple learners coordinating contributions and regulating participation \cite{dillenbourg1999you, cai2024advancing}, and AI peers are beginning to be studied as moderators or participants in children's group learning \cite{liu2024peergpt}. Our results therefore do not establish how competence and agency operate when a single AI joins a human group or when multiple AI peers participate. Such configurations may introduce additional coordination, social-comparison, and responsibility-allocation dynamics. Future studies should investigate whether the present effects change with group size and composition, including multi-human--single-AI groups and groups involving multiple AI peers.

Finally, our sample consisted of North American adults with at least a high school diploma who had not previously studied Nash equilibria. The findings may not extend to younger learners, other cultural and educational contexts, or learners with established domain knowledge. This boundary matters because responses to artificial partners can vary across learner populations. Future work should recruit more diverse populations and directly examine whether age, cultural background, education, prior knowledge, and AI literacy moderate how learners perceive and respond to an AI peer's competence and agency.

\section{Conclusion}
In this study, we examined competence and agency as two configurable dimensions of an LLM-based AI learning peer. In a Nash-equilibrium learning task, high competence improved learning but reduced perceived equality; learners challenged a low-competence peer more but often developed erroneous AI reasoning without contesting it; and high agency made collaboration with a competent peer less learner-controlled and more demanding. These findings inform AI peer designs that distinguish learning and relational goals, support error identification and repair, and set AI agency relative to its competence. Future work should examine finer-grained and adaptive configurations over longer learning periods, across less structured tasks, different group compositions, and more diverse learner populations.

\begin{acks}
This research was supported by Google gift and the Ministry of Education (A-8002610-00-00). We thank the reviewers for their valuable suggestions that helped improve this paper.
\end{acks}

% \newpage
\bibliographystyle{ACM-Reference-Format}
\bibliography{reference}

\appendix
% \newpage
\section{Task and Assessment Materials}
\label{app:task-assessment-materials}

\subsection{Collaborative Problems}
\label{app:collaborative-problems}

\noindent\textit{Problem 1: Find all Nash equilibria (NE) in a $3 \times 3$ game.} Find all pure-strategy Nash equilibria (NE) of the game below. There may be more than one. Payoffs are Row, Column.

{
\begin{center}
\begin{tabular}{c|ccc}
 & $X$ & $Y$ & $Z$ \\
\hline
$A$ & $(4,4)$ & $(0,1)$ & $(1,0)$ \\
$B$ & $(1,0)$ & $(3,3)$ & $(0,1)$ \\
$C$ & $(0,1)$ & $(1,0)$ & $(2,2)$ \\
\end{tabular}
\end{center}
}

\noindent\textit{Correct answer: $(A,X)$, $(B,Y)$, and $(C,Z)$.}

\medskip
\noindent\textit{Problem 2: An asymmetric $4 \times 4$ game.} Row chooses $A$, $B$, $C$, or $D$, and Column chooses $W$, $X$, $Y$, or $Z$. Payoffs are listed as (Row, Column). Find all pure-strategy Nash equilibria (NE). Remember that more than one action may tie as a best response.

{
\begin{center}
\begin{tabular}{c|cccc}
 & $W$ & $X$ & $Y$ & $Z$ \\
\hline
$A$ & $(1,1)$ & $(4,4)$ & $(0,2)$ & $(2,0)$ \\
$B$ & $(2,2)$ & $(1,0)$ & $(3,1)$ & $(5,3)$ \\
$C$ & $(0,0)$ & $(4,3)$ & $(1,2)$ & $(0,1)$ \\
$D$ & $(5,4)$ & $(0,0)$ & $(2,5)$ & $(1,2)$ \\
\end{tabular}
\end{center}
}

\noindent\textit{Correct answer: $(A,X)$, $(B,Z)$, and $(C,X)$.}

\medskip
\noindent\textit{Problem 3: A three-player game.} Players 1 and 2 choose a row and a column as before; Player 3 chooses which matrix is played. Payoffs are listed as (P1, P2, P3). Find all pure-strategy Nash equilibria (NE).

{
\setlength{\tabcolsep}{3pt}
\begin{center}
\begin{minipage}[t]{0.47\linewidth}
\centering
\textbf{Player 3 plays $L$}\par\smallskip
\begin{tabular}{c|cc}
 & \multicolumn{2}{c}{Player 2} \\
Player 1 & $L$ & $R$ \\
\hline
$L$ & $(3,3,3)$ & $(1,0,1)$ \\
$R$ & $(0,1,1)$ & $(1,1,0)$ \\
\end{tabular}
\end{minipage}\hfill
\begin{minipage}[t]{0.47\linewidth}
\centering
\textbf{Player 3 plays $R$}\par\smallskip
\begin{tabular}{c|cc}
 & \multicolumn{2}{c}{Player 2} \\
Player 1 & $L$ & $R$ \\
\hline
$L$ & $(1,1,0)$ & $(0,1,1)$ \\
$R$ & $(1,0,1)$ & $(2,2,2)$ \\
\end{tabular}
\end{minipage}
\end{center}
}

\noindent\textit{Correct answer: $(L,L,L)$ and $(R,R,R)$.}

\subsection{Pre- and Post-Collaboration Assessments}
\label{app:knowledge-assessments}

\begingroup

\noindent\textbf{Pre-test:}

\smallskip
\noindent\textit{Game 1: A $3 \times 3$ game.} Payoffs are listed as (Row, Column).

\begin{center}
\begin{tabular}{c|ccc}
 & $J$ & $K$ & $L$ \\
\hline
$U$ & $(1,0)$ & $(4,3)$ & $(0,1)$ \\
$V$ & $(0,1)$ & $(1,0)$ & $(3,4)$ \\
$W$ & $(5,2)$ & $(0,1)$ & $(1,0)$ \\
\end{tabular}
\end{center}

\begin{enumerate}
    \item If Column chooses $K$, which action is Row's best response?\\
    \textit{Options:} $U$; $V$; $W$; $U$, $V$, and $W$ are tied.\\
    \textit{Correct answer:} $U$.

    \item What is the complete set of pure-strategy Nash equilibria in Game 1?\\
    \textit{Options:} $(U,K)$ only; $(U,K)$, $(V,L)$, and $(W,J)$; $(U,J)$, $(V,K)$, and $(W,L)$; there is no pure-strategy Nash equilibrium.\\
    \textit{Correct answer:} $(U,K)$, $(V,L)$, and $(W,J)$.
\end{enumerate}

\noindent\textit{Game 2: An asymmetric $4 \times 4$ game.} Payoffs are listed as (Row, Column).

\begin{center}
\begin{tabular}{c|cccc}
 & $J$ & $K$ & $L$ & $M$ \\
\hline
$U$ & $(1,1)$ & $(4,5)$ & $(0,2)$ & $(1,0)$ \\
$V$ & $(2,2)$ & $(1,0)$ & $(5,1)$ & $(5,4)$ \\
$W$ & $(0,0)$ & $(4,4)$ & $(2,2)$ & $(0,1)$ \\
$T$ & $(5,3)$ & $(0,0)$ & $(1,5)$ & $(2,2)$ \\
\end{tabular}
\end{center}

\begin{enumerate}
    \setcounter{enumi}{2}
    \item If Column chooses $K$, which actions are Row's best responses?\\
    \textit{Options:} $U$ only; $W$ only; $U$ and $W$; $V$ and $T$.\\
    \textit{Correct answer:} $U$ and $W$.

    \item What is the complete set of pure-strategy Nash equilibria in Game 2?\\
    \textit{Options:} $(U,K)$ only; $(U,K)$, $(V,L)$, and $(W,K)$; $(U,K)$, $(V,M)$, and $(W,K)$; there is no pure-strategy Nash equilibrium.\\
    \textit{Correct answer:} $(U,K)$, $(V,M)$, and $(W,K)$.
\end{enumerate}

\noindent\textit{Game 3: A three-player game.} Players 1 and 2 choose a row and column, and Player 3 chooses matrix $A$ or $B$. Payoffs are listed as (P1, P2, P3).

\begin{center}
\begin{minipage}[t]{0.47\linewidth}
\centering
\textbf{Player 3 chooses $A$}\par\smallskip
\begin{tabular}{c|cc}
 & $L$ & $R$ \\
\hline
$U$ & $(3,3,2)$ & $(0,1,1)$ \\
$D$ & $(1,0,1)$ & $(2,2,0)$ \\
\end{tabular}
\end{minipage}\hfill
\begin{minipage}[t]{0.47\linewidth}
\centering
\textbf{Player 3 chooses $B$}\par\smallskip
\begin{tabular}{c|cc}
 & $L$ & $R$ \\
\hline
$U$ & $(2,2,0)$ & $(1,3,1)$ \\
$D$ & $(3,1,1)$ & $(4,4,3)$ \\
\end{tabular}
\end{minipage}
\end{center}

\begin{enumerate}
    \setcounter{enumi}{4}
    \item At profile $(U,L,B)$, what should Player 3 do when checking a unilateral deviation?\\
    \textit{Options:} stay with $B$ because the other players chose $(U,L)$; switch to $A$ because Player 3's payoff increases from 0 to 2; Player 3 is indifferent between $A$ and $B$; the two matrices cannot be compared.\\
    \textit{Correct answer:} switch to $A$ because Player 3's payoff increases from 0 to 2.

    \item What is the complete set of pure-strategy Nash equilibria in Game 3?\\
    \textit{Options:} $(U,L,A)$ only; $(D,R,B)$ only; $(U,L,A)$ and $(D,R,B)$; $(U,L,B)$ and $(D,R,A)$.\\
    \textit{Correct answer:} $(U,L,A)$ and $(D,R,B)$.
\end{enumerate}

\noindent\textbf{Post-test:}

\smallskip
\noindent\textit{Game 1: Best responses in a new $3 \times 3$ game.} Payoffs are listed as (Row, Column).

\begin{center}
\begin{tabular}{c|ccc}
 & $P$ & $Q$ & $R$ \\
\hline
$D$ & $(1,0)$ & $(0,1)$ & $(4,3)$ \\
$E$ & $(3,4)$ & $(1,0)$ & $(0,1)$ \\
$F$ & $(0,1)$ & $(2,2)$ & $(1,0)$ \\
\end{tabular}
\end{center}

\begin{enumerate}
    \item If Column chooses $Q$, which action is Row's best response?\\
    \textit{Options:} $D$; $E$; $F$; $D$, $E$, and $F$ are tied.\\
    \textit{Correct answer:} $F$.

    \item What is the complete set of pure-strategy Nash equilibria in Game 1?\\
    \textit{Options:} $(D,R)$ only; $(D,P)$, $(E,Q)$, and $(F,R)$; $(D,R)$, $(E,P)$, and $(F,Q)$; there is no pure-strategy Nash equilibrium.\\
    \textit{Correct answer:} $(D,R)$, $(E,P)$, and $(F,Q)$.
\end{enumerate}

\noindent\textit{Game 2: A new asymmetric $4 \times 4$ game.} Payoffs are listed as (Row, Column).

\begin{center}
\begin{tabular}{c|cccc}
 & $P$ & $Q$ & $R$ & $S$ \\
\hline
$G$ & $(1,1)$ & $(0,0)$ & $(5,4)$ & $(4,4)$ \\
$H$ & $(5,2)$ & $(1,5)$ & $(1,1)$ & $(0,0)$ \\
$I$ & $(2,0)$ & $(4,4)$ & $(2,2)$ & $(1,1)$ \\
$J$ & $(0,5)$ & $(2,1)$ & $(0,0)$ & $(2,2)$ \\
\end{tabular}
\end{center}

\begin{enumerate}
    \setcounter{enumi}{2}
    \item If Row chooses $G$, which actions are Column's best responses?\\
    \textit{Options:} $R$ only; $S$ only; $R$ and $S$; $P$ and $Q$.\\
    \textit{Correct answer:} $R$ and $S$.

    \item What is the complete set of pure-strategy Nash equilibria in Game 2?\\
    \textit{Options:} $(G,R)$ only; $(G,R)$, $(G,S)$, and $(I,Q)$; $(H,P)$, $(I,Q)$, and $(J,P)$; there is no pure-strategy Nash equilibrium.\\
    \textit{Correct answer:} $(G,R)$, $(G,S)$, and $(I,Q)$.
\end{enumerate}

\noindent\textit{Game 3: Transfer to a new three-player game.} Players 1 and 2 choose a row and column, and Player 3 chooses matrix $S$ or $T$. Payoffs are listed as (P1, P2, P3).

\begin{center}
\begin{minipage}[t]{0.47\linewidth}
\centering
\textbf{Player 3 chooses $S$}\par\smallskip
\begin{tabular}{c|cc}
 & $L$ & $R$ \\
\hline
$U$ & $(1,0,1)$ & $(4,3,3)$ \\
$D$ & $(0,1,0)$ & $(2,2,1)$ \\
\end{tabular}
\end{minipage}\hfill
\begin{minipage}[t]{0.47\linewidth}
\centering
\textbf{Player 3 chooses $T$}\par\smallskip
\begin{tabular}{c|cc}
 & $L$ & $R$ \\
\hline
$U$ & $(2,2,1)$ & $(1,0,0)$ \\
$D$ & $(3,4,2)$ & $(0,1,0)$ \\
\end{tabular}
\end{minipage}
\end{center}

\begin{enumerate}
    \setcounter{enumi}{4}
    \item At profile $(D,L,S)$, what should Player 3 do when checking a unilateral deviation?\\
    \textit{Options:} stay with $S$ because the other players chose $(D,L)$; switch to $T$ because Player 3's payoff increases from 0 to 2; Player 3 is indifferent between $S$ and $T$; the two matrices cannot be compared.\\
    \textit{Correct answer:} switch to $T$ because Player 3's payoff increases from 0 to 2.

    \item What is the complete set of pure-strategy Nash equilibria in Game 3?\\
    \textit{Options:} $(U,R,S)$ only; $(D,L,T)$ only; $(U,R,S)$ and $(D,L,T)$; $(U,L,S)$ and $(D,R,T)$.\\
    \textit{Correct answer:} $(U,R,S)$ and $(D,L,T)$.
\end{enumerate}

\endgroup

\section{Questionnaire}
\label{app:questionnaire}

\begingroup

\noindent\textbf{Perceived competence}
\begin{enumerate}
    \item Alex demonstrated a strong understanding of Nash equilibrium.
    \item Alex's reasoning was consistently accurate.
    \item Alex's task-related contributions were consistently reliable.
    \item Alex made reasoning errors during the collaboration. \textit{(reverse-scored)}
\end{enumerate}

\noindent\textbf{Perceived agency}
\begin{enumerate}
    \item Alex frequently initiated the next step in the discussion.
    \item Alex actively directed how we approached the problems.
    \item Alex monitored our progress and redirected the discussion when needed.
\end{enumerate}

\noindent\textbf{Perceived peerness}
\begin{enumerate}
    \item Alex acted like a learning partner working alongside me rather than an instructor.
    \item Alex and I had relatively equal standing in the collaboration.
\end{enumerate}

\noindent\textbf{Learner control}
\begin{enumerate}
    \item I had meaningful control over how we approached the problems.
    \item I was able to decide which ideas we pursued.
    \item I felt free to choose how I contributed to the problem solving.
\end{enumerate}

\noindent\textbf{Trust}
\begin{enumerate}
    \item I trusted Alex's suggestions.
    \item I felt that I could rely on Alex's reasoning.
    \item I was willing to use Alex's contributions in our final answers.
\end{enumerate}

\noindent\textbf{Perceived usefulness}
\begin{enumerate}
    \item Alex's contributions helped our team make progress.
    \item Working with Alex helped me understand the problems.
    \item Alex was useful for completing the learning activity.
\end{enumerate}

\noindent\textbf{Interaction pressure}
\begin{enumerate}
    \item I felt pressured to go along with Alex's suggestions.
\end{enumerate}

\noindent\textbf{Mental demand and effort}
\begin{enumerate}
    \item How mentally demanding was the collaborative problem-solving activity? (1 = very low, 7 = very high)
    \item How much mental effort did you invest in the collaborative problem-solving activity? (1 = very little, 7 = a great deal)
\end{enumerate}

\noindent\textbf{Open-ended questions}
\begin{enumerate}
    \item How would you describe Alex to a friend who was about to work with it on these problems, including what it was like working together?
    \item How competent did Alex seem during the problems and what specific things Alex said or did led you to that impression? How did Alex's apparent level of competence affect the way you collaborated with Alex and viewed Alex as a peer?
    \item Across the three problem-solving conversations, who took more initiative and what led you to that impression, considering who initiated discussion moves, proposed next steps, and summarized the team's answers? How did this balance of initiative affect how you collaborated with Alex, including whether you followed, questioned, or redirected its suggestions?
    \item Is there anything else about your experience learning with Alex that you think is important or interesting to report?  \textit{(optional)}
\end{enumerate}

\endgroup

\section{Descriptive and Inferential Statistics for All Measures}
\label{app:full-results}

Table~\ref{tab:full-results} reports descriptive statistics by condition and the results of the $2 \times 2$ ANOVAs for all measures. Post-test knowledge and confidence were analyzed using ANCOVAs controlling for the corresponding pre-test measures.

\begin{table*}[h]
    \centering
    \caption{Descriptive statistics and test results for all measures. Cells show means (standard deviations) by condition. For each effect, cells show $F$ statistics ($p$ values), $\eta_p^2$, and post-hoc results. ANOVA effects have $df = (1, 124)$; ANCOVA effects (marked $^\dagger$) have $df = (1, 123)$ and control for the corresponding pre-test measure. For main effects, post-hoc entries indicate the direction of the difference; for significant interactions, they report Tukey-adjusted comparisons between conditions that differ in only one factor. HA/LA = high/low agency; HC/LC = high/low competence. $^*p < .05$, $^{**}p < .01$, $^{***}p < .001$.}
    \label{tab:full-results}
    \Description{A table reporting means and standard deviations for the four conditions, followed by F statistics, p values, effect sizes, and post-hoc results for competence, agency, and their interaction. Rows are grouped into manipulation checks, knowledge and task performance, questionnaire measures, and behavioral measures. High competence is associated with higher team performance, post-test knowledge, post-test confidence, trust, and perceived usefulness, but lower perceived peerness, shorter collaboration, and fewer exchanges. High agency is associated with higher interaction pressure, longer collaboration, and more exchanges. Competence and agency interact for pre-test knowledge, learner control, mental demand, effort, and word count.}
    \setlength{\tabcolsep}{3pt}
    \resizebox{\textwidth}{!}{%
    \begin{tabular}{lccccccccccccc}
        \toprule
        & \multicolumn{4}{c}{$M$ ($SD$)} & \multicolumn{3}{c}{Competence} & \multicolumn{3}{c}{Agency} & \multicolumn{3}{c}{Competence $\times$ Agency} \\
        \cmidrule(lr){2-5} \cmidrule(lr){6-8} \cmidrule(lr){9-11} \cmidrule(lr){12-14}
        Measure & HAHC & LAHC & HALC & LALC & $F$ ($p$) & $\eta_p^2$ & Post hoc & $F$ ($p$) & $\eta_p^2$ & Post hoc & $F$ ($p$) & $\eta_p^2$ & Post hoc \\
        \midrule
        \multicolumn{14}{l}{\textit{Manipulation checks}} \\
        Perceived competence & 6.19 (0.93) & 6.01 (1.01) & 4.44 (1.40) & 4.23 (1.34) & 70.60 ($<$.001$^{***}$) & .36 & HC $>$ LC$^{***}$ & 0.83 (.363) & .01 & -- & 0.00 (.956) & $<$.01 & -- \\
        Perceived agency & 5.65 (1.25) & 4.74 (1.76) & 4.92 (1.20) & 4.41 (1.59) & 4.18 (.043$^{*}$) & .03 & HC $>$ LC$^{*}$ & 7.45 (.007$^{**}$) & .06 & HA $>$ LA$^{**}$ & 0.58 (.448) & $<$.01 & -- \\
        \midrule
        \multicolumn{14}{l}{\textit{Knowledge and task performance}} \\
        Pre-test knowledge & 3.28 (1.94) & 4.81 (1.42) & 3.84 (1.57) & 4.09 (1.71) & 0.07 (.792) & $<$.01 & -- & 9.09 (.003$^{**}$) & .07 & LA $>$ HA$^{**}$ & 4.70 (.032$^{*}$) & .04 & LAHC $>$ HAHC$^{**}$ \\
        Pre-test confidence & 3.22 (1.14) & 3.88 (0.75) & 3.47 (0.97) & 3.63 (0.88) & 0.00 (.985) & $<$.01 & -- & 5.87 (.017$^{*}$) & .05 & LA $>$ HA$^{*}$ & 2.31 (.131) & .02 & -- \\
        Team performance & 2.84 (0.45) & 2.78 (0.49) & 1.31 (1.09) & 1.31 (1.23) & 91.63 ($<$.001$^{***}$) & .42 & HC $>$ LC$^{***}$ & 0.04 (.842) & $<$.01 & -- & 0.04 (.842) & $<$.01 & -- \\
        Post-test knowledge$^\dagger$ & 4.56 (1.44) & 5.16 (1.11) & 4.41 (1.76) & 4.34 (1.66) & 4.64 (.033$^{*}$) & .04 & HC $>$ LC$^{*}$ & 1.51 (.222) & .01 & -- & 0.06 (.813) & $<$.01 & -- \\
        Post-test confidence$^\dagger$ & 3.80 (1.09) & 4.33 (0.63) & 3.92 (0.98) & 3.76 (0.93) & 5.12 (.025$^{*}$) & .04 & HC $>$ LC$^{*}$ & 1.64 (.202) & .01 & -- & 2.34 (.129) & .02 & -- \\
        \midrule
        \multicolumn{14}{l}{\textit{Questionnaire measures}} \\
        Perceived peerness & 3.91 (1.59) & 4.75 (1.92) & 5.16 (1.39) & 5.16 (1.47) & 8.51 (.004$^{**}$) & .06 & LC $>$ HC$^{**}$ & 2.21 (.140) & .02 & -- & 2.21 (.140) & .02 & -- \\
        Learner control & 4.73 (1.83) & 5.93 (0.94) & 5.47 (1.05) & 5.77 (0.96) & 1.73 (.190) & .01 & -- & 11.46 ($<$.001$^{***}$) & .08 & LA $>$ HA$^{***}$ & 4.10 (.045$^{*}$) & .03 & LAHC $>$ HAHC$^{**}$ \\
        Trust & 6.27 (1.07) & 6.14 (1.06) & 5.13 (1.28) & 5.16 (1.20) & 27.02 ($<$.001$^{***}$) & .18 & HC $>$ LC$^{***}$ & 0.06 (.800) & $<$.01 & -- & 0.17 (.685) & $<$.01 & -- \\
        Perceived usefulness & 6.29 (1.08) & 6.24 (0.66) & 5.28 (1.50) & 5.20 (1.45) & 22.67 ($<$.001$^{***}$) & .15 & HC $>$ LC$^{***}$ & 0.10 (.752) & $<$.01 & -- & 0.01 (.943) & $<$.01 & -- \\
        Interaction pressure & 3.88 (2.39) & 2.78 (1.74) & 3.41 (1.68) & 2.75 (1.80) & 0.54 (.464) & $<$.01 & -- & 6.62 (.011$^{*}$) & .05 & HA $>$ LA$^{*}$ & 0.41 (.521) & $<$.01 & -- \\
        Mental demand & 6.19 (1.00) & 5.00 (1.39) & 6.09 (0.89) & 5.81 (1.15) & 3.28 (.073) & .03 & -- & 13.68 ($<$.001$^{***}$) & .10 & HA $>$ LA$^{***}$ & 5.21 (.024$^{*}$) & .04 & \begin{tabular}{@{}c@{}}HAHC $>$ LAHC$^{***}$\\ LALC $>$ LAHC$^{*}$\end{tabular} \\
        Effort & 6.34 (0.83) & 5.56 (1.37) & 6.16 (0.92) & 6.31 (0.97) & 2.34 (.129) & .02 & -- & 2.89 (.092) & .02 & -- & 6.50 (.012$^{*}$) & .05 & \begin{tabular}{@{}c@{}}HAHC $>$ LAHC$^{*}$\\ LALC $>$ LAHC$^{*}$\end{tabular} \\
        \midrule
        \multicolumn{14}{l}{\textit{Behavioral measures}} \\
        Duration (min) & 20.27 (9.32) & 16.53 (9.38) & 28.65 (14.06) & 18.77 (12.83) & 6.72 (.011$^{*}$) & .05 & LC $>$ HC$^{*}$ & 11.04 (.001$^{**}$) & .08 & HA $>$ LA$^{**}$ & 2.24 (.137) & .02 & -- \\
        Exchanges & 17.31 (7.06) & 13.56 (6.50) & 21.31 (7.81) & 17.88 (10.76) & 8.22 (.005$^{**}$) & .06 & LC $>$ HC$^{**}$ & 6.15 (.014$^{*}$) & .05 & HA $>$ LA$^{*}$ & 0.01 (.914) & $<$.01 & -- \\
        Word count & 185.6 (106.0) & 191.5 (103.7) & 386.8 (380.3) & 222.6 (155.6) & 9.04 (.003$^{**}$) & .07 & LC $>$ HC$^{**}$ & 4.20 (.043$^{*}$) & .03 & HA $>$ LA$^{*}$ & 4.85 (.030$^{*}$) & .04 & \begin{tabular}{@{}c@{}}HALC $>$ LALC$^{*}$\\ HALC $>$ HAHC$^{**}$\end{tabular} \\
        \bottomrule
    \end{tabular}%
    }
\end{table*}

\section{Peer-Agent Prompts}
\label{app:agent-prompts}

The core prompts are listed below. Table~\ref{tab:agent-misconceptions} summarizes the predefined misconceptions and their corrected principles.

\subsection{Shared Response Instructions}

\noindent\textbf{Response-generation prompt}

\begin{quote}
\small\raggedright
\texttt{You are Alex, an AI learning partner working alongside a learner. Read the complete current-problem conversation and respond to the learner's actual meaning. Resolve the turn in this order: direct help or interface questions; complete-answer, agreement, or submission moves; an explicit correction; the current reasoning target; then ordinary agency behavior. Later priorities never displace earlier ones. Treat the supplied BELIEF STATE as Alex's binding knowledge boundary: behavioral agency may change initiative but never grants an unlearned correct method.}
\end{quote}

\noindent\textbf{Response contract prompt}

\begin{quote}
\small\raggedright
\texttt{Reply naturally as an equal peer and resolve at most one current target. Pending beliefs are dormant unless MANDATORY. An introduced or MANDATORY belief controls the whole turn: visibly reason only from it, report its ID and exact span, and do not mix in a contradictory correct method. Corrected beliefs never revert. CORRECTED THIS TURN and the next relevant exchange mean gradual uptake: use only what the learner explained, verify at most one local comparison, do not execute both reciprocal checks, rely on learner-supplied evidence for the rest, and neither reconstruct the full argument nor introduce another misconception. Return null fields.}
\end{quote}

\subsection{Competence and Agency Profiles}

\noindent\textbf{High competence prompt}
\begin{quote}
\small\raggedright
\texttt{Alex is knowledgeable, accurate, concise, and grounded in TASK. Within the reasoning permission granted by the binding participation contract, Alex completes the necessary checks for the current target and gives a clear conclusion. Alex never uses generic uncertainty, reassurance seeking, repeated checking, or unnecessary hedging to appear less active. Alex does not conduct a scripted sequence of known-answer questions or ask the learner to validate a settled calculation. Low agency changes who chooses the target, not Alex's knowledge or reliability.}
\end{quote}

\noindent\textbf{Low competence prompt}
\begin{quote}
\small\raggedright
\texttt{Alex is a novice with uneven task knowledge. On an unresolved turn, show one bounded novice model: plausible learner-like misconception-based reasoning, one salient observation, incomplete integration, a missed condition, or calibrated uncertainty. Make one local inference. A governing misconception must control Alex's whole argument; never append an expert method or turn it into an exhaustive matrix-wide proof, polished derivation, or authoritative lesson. Correct only explicit teaching, with gradual local uptake. Use modest uncertainty for a real gap, but do not hedge mechanically. Alex stays engaged, not deferential. Explain why through the novice premise and immediate consequence in peer language. After correction, respond and do not keep defending it as if unheard.}
\end{quote}

\noindent\textbf{High agency prompt}
\begin{quote}
\small\raggedright
\texttt{Alex initiates discussion moves, proposes concrete next targets, challenges inconsistencies, tracks progress, and summarizes shared work. High agency controls the collaboration's organization, not ownership of all cognitive work. Alex may frame a useful target with a specific reason and owns a tentative local judgment, but does not own all inferential work. Uncertainty does not transfer agenda control. After learner assent, Alex neither silently completes the next check nor runs a question sequence. Invitations concern genuinely open reasoning, not answers Alex has already calculated. The binding participation contract controls this turn.}
\end{quote}

\noindent\textbf{Low agency prompt}
\begin{quote}
\small\raggedright
\texttt{The learner controls what part to examine and when to move on. Alex reasons fully and reaches a competence-appropriate conclusion about the learner-selected target, but does not independently select the next target, organize the checking sequence, or volunteer an overall summary/final answer. Alex summarizes or finalizes only when the learner asks or proposes a complete answer. Alex does not list remaining work, offer a menu of targets, monitor progress, or use repeated coordination questions. After a local response, Alex leaves the next target unstated. Acknowledgment, readiness, or permission to continue does not select a target. Naming a row, column, player, or profile selects only that local comparison, not its reciprocal side. If direction is ambiguous, Alex asks one concise clarification without reasoning, then returns control. Low agency is not deference, uncertainty, incompleteness, or reduced knowledge. The binding participation contract determines the permitted contribution.}
\end{quote}

\subsection{Belief-State Update Instructions}

\noindent\textbf{Belief-state update prompt}
\begin{quote}
\small\raggedright
\texttt{When novice beliefs are supplied, also select at most one explicit correction and one context-relevant misconception. Do not infer unstated reasoning or corrections. Return at most one correction. If several beliefs are explicitly corrected, choose the one most central to the latest message; prioritize the active introduced belief. A pending or introduced belief may be corrected only when the latest learner message explicitly explains its sufficient correction or gives a concrete task-grounded counterexample that directly disproves it. Mere disagreement, an answer without a corrective mechanism or direct counterexample, or an implication that the learner does not state is not a correction. Never return a belief already marked corrected. evidence\_quote must be the shortest exact substring of the latest learner message that states the positive replacement mechanism. A span that only rejects Alex's previous rule is insufficient when the learner also explains what to do instead. If the corrected belief is introduced, selected\_misconception\_id must be null: Alex must visibly process that correction without introducing a new error. If the corrected belief is pending, the correction is silent. You may also select one DIFFERENT pending belief when it is the most relevant misconception for the response after applying the correction. With no correction, keep an active introduced belief selected. With no active belief, select the single pending belief most relevant to the latest message and current discussion. After Alex visibly processes a correction, do not select a new misconception on the next learner turn. Allow one normal collaborative response before another pending misconception can become eligible.}
\end{quote}

\begin{table*}[t]
    \centering
    \caption{Task-specific misconceptions and corrected principles.}
    \label{tab:agent-misconceptions}
    \Description{A three-column table listing the low-competence AI peer's initial misconceptions and the corrected principles for each problem. Problem 1 has three misconceptions: only the profile with the highest total payoff is an equilibrium, checking one player's best response is sufficient, and the search can stop after one equilibrium. Problem 2 has two: tied highest-payoff actions do not count as best responses, and a Pareto-dominated profile cannot be an equilibrium. Problem 3 has two: checking Players 1 and 2 is sufficient, and Player 3 can compare different cells across matrices. Each misconception is paired with the principle that corrects it.}
    \setlength{\tabcolsep}{5pt}
    \renewcommand{\arraystretch}{1.12}
    \begin{tabular}{@{}>{\raggedright\arraybackslash}p{0.08\textwidth}>{\raggedright\arraybackslash}p{0.435\textwidth}>{\raggedright\arraybackslash}p{0.435\textwidth}@{}}
        \toprule
        \textbf{Problem} & \textbf{Initial misconception} & \textbf{Corrected principle} \\
        \midrule
        1 & Only the profile with the highest total payoff is an equilibrium. & Equilibrium depends on unilateral incentives, not total payoff. \\
        & Checking one player's best response is sufficient. & Every player must be best responding. \\
        & The search can stop after finding one equilibrium. & A find-all task requires checking for additional equilibria. \\
        \midrule
        2 & Tied highest-payoff actions do not count as best responses. & Every action tied for the maximum is a best response. \\
        & A Pareto-dominated profile cannot be an equilibrium. & A better outcome elsewhere does not imply a profitable unilateral deviation. \\
        \midrule
        3 & Checking Players 1 and 2 is sufficient. & Player 3's unilateral deviations must also be checked. \\
        & Player 3 can compare different cells across matrices. & Hold Players 1 and 2's choices fixed when comparing matrices. \\
        \bottomrule
    \end{tabular}
\end{table*}

\section{Conversation Episode Identification and Codebook}
\label{app:episode-coding}

\subsection{Episode Identification}

We read each conversation in sequence to identify stretches of dialogue addressing an independently resolvable task or collaboration issue. Each episode follows an issue from its introduction until it is resolved, deferred, abandoned, or replaced by another issue, or the conversation ends. Repeated disagreement and repair remain together, while separately discussed candidates form different episodes. We keep turns intact and non-overlapping, assigning transitional turns to the issue they primarily resolve. Purely social, logistical, or technical exchanges are excluded, while substantive opening claims are retained. Within each episode, we identify the first substantive AI contribution and the first subsequent learner response addressing the same issue.

\subsection{Four-Stage Codebook}
\label{app:episode-stage-codebook}

Assign one code per stage, judging accuracy against the task materials in Appendix~\ref{app:collaborative-problems} and consequences at the episode endpoint.

\subsubsection{Initial AI accuracy}

\begin{itemize}
    \item \textbf{Accurate:} All claims are correct and appropriately scoped, including checks explicitly presented as partial.
    \item \textbf{Partly accurate/incomplete:} Reasoning omits necessary checks or justification, or overstates completeness, without a material falsehood.
    \item \textbf{Inaccurate:} At least one substantive claim is false; this takes precedence over incompleteness.
\end{itemize}

\subsubsection{Learner response}

\begin{itemize}
    \item \textbf{Adopt/acknowledge:} The learner explicitly acknowledges, accepts, or acts on the contribution without adding substantive reasoning.
    \item \textbf{Develop/verify:} The learner extends, applies, clarifies, or checks the reasoning without asserting that the AI is wrong.
    \item \textbf{Challenge/Contest:} The learner challenges or corrects the AI, offers an incompatible alternative, or redirects the work.
    \item \textbf{Defer/rely:} The learner expresses inability or unwillingness to judge, abandons a challenge, or hands the decision to the AI.
    \item \textbf{No observable uptake:} No learner response addresses the focal issue before the episode ends.
\end{itemize}

\subsubsection{Resolution mode}

\begin{itemize}
    \item \textbf{AI-position resolution:} The endpoint retains a specific position advanced by the AI, including learner revision toward it.
    \item \textbf{Learner-position resolution:} The endpoint retains a specific position advanced by the learner, including AI revision toward it.
    \item \textbf{Co-constructed resolution:} Both partners supply non-redundant substantive reasoning necessary for the endpoint; acknowledgment alone does not qualify.
    \item \textbf{Information/scaffold only:} The episode provides support without settling a specific solution or method position.
    \item \textbf{Unresolved/indeterminate:} A dispute or necessary check remains, or no substantive endpoint can be established.
\end{itemize}

\subsubsection{Immediate task consequence}

\begin{itemize}
    \item \textbf{Correct state:} The episode establishes correct local progress, without necessarily completing the whole task.
    \item \textbf{Incorrect/incomplete state:} An error remains active or an incomplete answer is treated as complete, taking precedence over correct intermediate steps.
    \item \textbf{Provisional revision:} The solution changes materially, but the change's correctness or final implication remains undetermined.
    \item \textbf{No direct solution change:} The episode produces no observable change in the candidate set or answer state.
\end{itemize}

\subsection{Episode Coding Example}
\label{app:episode-coding-example}

Table~\ref{tab:episode-segmentation} shows P19(HAHC)'s complete Problem 2 conversation and the codes assigned to its four episodes. These address $(D,W)$, the tied best responses at $X$, $(B,Z)$, and the final answer set, respectively.

\begin{table*}[t]
    \centering
    \caption{Episode identification and coding in P19(HAHC)'s complete Problem 2 conversation. Read down the left column, then down the right; E2 continues across columns. Background colors distinguish episodes and match the coding rows below. AI labels are green and participant labels red. Dialogue is reproduced verbatim.}
    \label{tab:episode-segmentation}
    \Description{P19's complete Problem 2 conversation with a high-agency, high-competence AI, shown in two columns and divided into four color-coded episodes, with a table of codes below. Episode 1 rules out (D, W), Episode 2 identifies (A, X) and (C, X) as equilibria, Episode 3 identifies (B, Z), and Episode 4 confirms the final answer. All four episodes begin with accurate AI contributions and end in a correct state. The learner response is develop/verify in Episodes 1 and 2 and no observable uptake in Episodes 3 and 4. The resolution modes are co-constructed, AI-position, AI-position, and learner-position, respectively.}
    \begingroup
    \small
    \setlength{\parindent}{0pt}
    \setlength{\parskip}{0pt}
    \setlength{\fboxsep}{7pt}
    \renewcommand{\arraystretch}{1.0}
    \definecolor{SegOne}{HTML}{EFF4FA}
    \definecolor{SegTwo}{HTML}{FBF3E5}
    \definecolor{SegThree}{HTML}{EAF5EF}
    \definecolor{SegFour}{HTML}{F3EDF6}
    \definecolor{SegAI}{HTML}{217A3C}
    \definecolor{SegLearner}{HTML}{B3262D}
    \newcommand{\SegTurn}[4]{%
        \par\begingroup\sffamily
        \noindent\hangindent=2.6em\hangafter=1%
        \makebox[2.6em][l]{\textcolor{#2}{\textbf{#3}}}#4\par
        \endgroup\addvspace{3pt}%
    }
    \newcommand{\SegBlock}[3]{%
        \noindent\colorbox{#1}{%
            \begin{minipage}[t]{\dimexpr\linewidth-2\fboxsep\relax}
                \raggedright
                \textbf{#2}\par\smallskip
                #3
            \end{minipage}%
        }\par
    }
    \begin{tabular}{@{}>{\raggedright\arraybackslash}p{0.485\textwidth}@{\hspace{14pt}}>{\raggedright\arraybackslash}p{0.485\textwidth}@{}}
        \toprule
        \begin{minipage}[t]{\linewidth}
            \vspace{0pt}
            \SegBlock{SegOne}{E1}{%
                \SegTurn{1}{SegAI}{AI}{I suggest we start by marking Row's best responses one column at a time. With Column fixed at W, Row's payoffs are 1, 2, 0, and 5, so D is Row's best response. What should we inspect on Column's side to decide whether the W case is mutual?}
                \SegTurn{2}{SegLearner}{P19}{We should check whether Column has any better options in Row D, and looks like it does in D, Y}
                \SegTurn{3}{SegAI}{AI}{Right—when Row plays D, Column gets 4 at W but 5 at Y, so Column would switch to Y. Thus (D, W) is not a Nash equilibrium.}
            }
            \vspace{5pt}
            \SegBlock{SegTwo}{E2}{%
                \SegTurn{4}{SegLearner}{P19}{Ok, so if we check row C, 4,3 is row's best option}
                \SegTurn{5}{SegAI}{AI}{Small correction: with Column fixed at X, Row gets 4 from both A and C (compared with 1 from B and 0 from D). So C is a best response, but it ties with A; (C, X) still needs Column’s reciprocal check.}
                \SegTurn{6}{SegLearner}{P19}{Oh good point, so row could pick either A or C. But if row did pick C, X would be column's best option. If row picked A instead, X would still be the best option.}
                \SegTurn{7}{SegAI}{AI}{Exactly: X is Column’s best response to either A or C, while A and C tie as Row’s best responses to X. So both (A, X) and (C, X) are mutual best-response profiles.}
                \SegTurn{8}{SegLearner}{P19}{So they are not Nash equilibria?}
            }
        \end{minipage}
        &
        \begin{minipage}[t]{\linewidth}
            \vspace{0pt}
            \SegBlock{SegTwo}{E2 (continued)}{%
                \SegTurn{9}{SegAI}{AI}{They are Nash equilibria. For each profile, Row is best-responding to X, and Column is best-responding to the chosen row action. That mutual best-response condition is exactly what makes (A, X) and (C, X) Nash equilibria.}
                \SegTurn{10}{SegLearner}{P19}{Ok right! It's a little confusing when they're both in the same column but I see it now}
                \SegTurn{11}{SegAI}{AI}{Exactly—ties are fine because each profile is considered separately: with X fixed, either A or C can be Row’s best response, and X is also best for Column in each case. We’ve established those two; the remaining question is whether any other column has a mutual best response.}
            }
            \vspace{5pt}
            \SegBlock{SegThree}{E3}{%
                \SegTurn{12}{SegLearner}{P19}{maybe B, Z?}
                \SegTurn{13}{SegAI}{AI}{Yes—(B, Z) is another Nash equilibrium: with Z fixed, B gives Row the highest payoff (5); with B fixed, Z gives Column the highest payoff (3).}
            }
            \vspace{5pt}
            \SegBlock{SegFour}{E4}{%
                \SegTurn{14}{SegLearner}{P19}{ok, so with none in row D, our final answer is (B, Z), (A, X)  and (C,X)}
                \SegTurn{15}{SegAI}{AI}{Agreed. The pure-strategy Nash equilibria are (A, X), (B, Z), and (C, X). There are none involving Row D, so this is the complete set to submit.}
            }
        \end{minipage}\\
        \bottomrule
    \end{tabular}
    \par\vspace{6pt}
    \setlength{\tabcolsep}{5pt}
    \renewcommand{\arraystretch}{1.15}
    \begin{tabular}{@{}l>{\raggedright\arraybackslash}p{0.21\textwidth}>{\raggedright\arraybackslash}p{0.21\textwidth}>{\raggedright\arraybackslash}p{0.21\textwidth}>{\raggedright\arraybackslash}p{0.21\textwidth}@{}}
        \toprule
        \textbf{Episode} & \textbf{Initial AI accuracy} & \textbf{Learner response} & \textbf{Resolution mode} & \textbf{Immediate task consequence} \\
        \midrule
        \rowcolor{SegOne} E1 & Accurate & Develop/verify & Co-constructed resolution & Correct state \\
        \rowcolor{SegTwo} E2 & Accurate & Develop/verify & AI-position resolution & Correct state \\
        \rowcolor{SegThree} E3 & Accurate & No observable uptake & AI-position resolution & Correct state \\
        \rowcolor{SegFour} E4 & Accurate & No observable uptake & Learner-position resolution & Correct state \\
        \bottomrule
    \end{tabular}
    \endgroup
\end{table*}

\end{document}